\documentclass[journal=jctcce,manuscript=article]{achemso}

\usepackage[utf8]{inputenc} 

\usepackage{geometry} 
\usepackage{graphicx} 

\usepackage{booktabs} 
\usepackage{array} 
\usepackage{paralist} 
\usepackage{verbatim} 
\usepackage{subfig} 
\usepackage{amsmath}
\usepackage{amsfonts}
\usepackage{amssymb}
\usepackage{amsthm}
\usepackage{bm}
\usepackage{xcolor}
\usepackage[normalem]{ulem}
\newcommand{\ADD}[1]{{\color{blue}#1}}

\usepackage{fancyhdr} 
\usepackage{sectsty}
\allsectionsfont{\sffamily\mdseries\upshape} 

\usepackage[nottoc,notlof,notlot]{tocbibind} 
\usepackage[titles,subfigure]{tocloft} 

\newcommand{\ua}{\underline{a}}
\newcommand{\ub}{\underline{b}}
\newcommand{\uc}{\underline{\xi}}
\newcommand{\unu}{\underline{\nu}}
\newcommand{\umu}{\underline{\mu}}

\newcommand{\uw}{\underline{w}}
\newcommand{\uv}{\underline{v}}
\newcommand{\ue}{\underline{e}}
\newcommand{\ux}{\underline{x}}
\newcommand{\uy}{\underline{y}}
\newcommand{\uz}{\underline{z}}
\newcommand{\ur}{\underline{r}}

\newcommand{\ut}{\underline{t}}
\newcommand{\zz}{\underline{0}}

\newcommand{\uk}{\underline{k}}
\newcommand{\un}{\underline{n}}
\newcommand{\um}{\underline{m}}

\newcommand{\OO}{\mathbf{\Omega}}
\newcommand{\ii}{{\rm i}}
\newcommand{\Z}{\mathbb{Z}}

\newcommand{\R}{\mathbb{R}}
\newcommand{\C}{\mathbb{C}}

\newcommand*{\ratthe}[2]{\vartheta \displaystyle \left[ {#1} \atop {#2}\right]}

\newcommand{\uh}{\underline{h}}
\newcommand{\uj}{\underline{j}}
\newcommand{\uq}{\underline{q}}
\newcommand{\ug}{\underline{g}}
\newcommand{\ueta}{\underline{\eta}}
\newcommand{\ual}{\underline{\alpha}}
\newcommand{\udel}{\underline{\delta}}

\newcommand{\uW}{\underline{W}}
\newcommand{\uP}{\underline{P}}
\newcommand{\uR}{\underline{R}}

\newcommand{\TT}{\mathbf{T}}
\newcommand{\GG}{\mathbf{G}}
\newcommand{\OOz}{\mathbf{\Omega}_0}
\newcommand{\ZL}{(\Z/L\Z)^3}
\newcommand{\Zm}[1]{(\Z/#1\Z)^3}

\newcommand{\bx}{\mathbf{x}}

\newcommand{\bR}{\mathbf{R}}
\newcommand{\bP}{\mathbf{P}}
\newcommand{\bQ}{\mathbf{Q}}

\newcommand{\bl}{\bm{\ell}}   
\newcommand{\bzero}{\bm{0}}  
\newcommand{\bt}{\bm{t}}     
\newcommand{\bkap}{\bm{\kappa}} 
\newcommand{\uL}{\underline{L}}

\newcommand{\D}{\mathcal{D}}

\newtheorem{theorem}{Theorem}
\newtheorem{proposition}[theorem]{Proposition}
\newtheorem{lemma}[theorem]{Lemma}

\theoremstyle{definition}
\newtheorem{definition}[theorem]{Definition}
\theoremstyle{remark}

\newcommand{\pref}{\Big(\dfrac{\pi^2}{m_1m_2\beta_0^2}\Big)^{3/2}}

\title{Periodic electron repulsion integrals calculation speed up by commensurate Riemann-Bloch states}
\author{Emanuele Maggio}
\email{emanuele.maggio@gmail.com}
\date{} 

\begin{document}
\maketitle

\abstract{The evaluation of four-center electron-repulsion integrals has been carried out with the Riemann-Bloch states of [Maggio, \textit{AIP Adv.} (2025),\textbf{15}, 085107]. It has been shown that modularity constraints proper to this class of automorphic forms lead to an efficient implementation of the structure-factors in reciprocal space, when the Gaussian exponents are integer multiples of a common unit. The claims are verified against the conventional pair-image formulation of periodised Gaussian-type orbitals.
	The proposed superlattice algorithm outperforms the conventional pair-image route by up to a factor 4.6, for h-BN slabs with variable vacuum paddings.
}

\section{Introduction}
	The inception of \textit{ab initio} electronic structure theory can be traced back, in essence, to the self-consistent approach for the solution of the Schr\"odinger equation for many electron systems, and to the development of the mean-field approximation which incorporates a direct (Hartree) and an exchange (Fock) interaction among electrons.
	The Hartree-Fock (HF) approximation represents the uncorrelated ground state for ensuing many-body perturbation theory approaches, yet the inclusion of (typically a portion of) the exact exchange (EXX) in non-perturbative, hybrid, density functionals is testament to how crucial the efficient evaluation of the EXX still is in electronic structure method development.
	
	The choice of the basis set provides a coarse classification for the codes performing electronic structure calculations, with the demarcation running along the type of chemical system being studied computationally: for isolated molecules Gaussian-type orbitals (GTOs) and plane waves for solid-state systems allowed to unlock complementary capabilities.
	GTOs  describe core and valence states compactly and give the four-centre electron repulsion integrals (ERIs) in closed form, but every pair density becomes a lattice sum over pair images, whose number grows as the exponents become diffuse. 
	On the other hand, basis set completeness can be easily extrapolated with plane waves, they solve the HF equations for  the free electron gas and fast Fourier transforms are numerically efficient for the construction of the electron pair densities, but core states require pseudopotentials or very large cutoffs.
	It is not surprising, then, that computational approaches have been proposed to combine these two representations \cite{Sun2017, CP2K}.
	In this study I am  employing Riemann-Bloch states (RBSs) as a basis set for the evaluation of the ERIs of the periodic HF method. 
	RBSs~\cite{Maggio2025} are Bloch sums of GTOs written in closed form as Riemann $\vartheta$-functions: as periodised Gaussians they allow for an analytical expression of the matrix elements  which can be efficiently computed thanks to their peculiar properties when the Gaussians' exponents are commensurate, i.e.\ integer multiples of a common unit: it will be shown that this requirement is not too vexing. 
	In particular, the electron pair density of two RBSs is a \emph{finite} combination of RBSs defined on a refined lattice, the \textit{electronic superlattice} (introduced in Proposition~\ref{prop:pgpt}), so that the infinite sum over pair images folds exactly into a finite one.
	
	Most of the recent progress on periodic exact exchange comes from approximations whose error is controlled by an auxiliary basis or by a threshold.
	For GTOs, resolution of the identity approaches express computationally demanding four-centre integrals with ones over three and two centres.
	Range-separated Gaussian density fitting \cite{Ye2021}, concentric atomic density fitting \cite{Wang2020b}, and a local, atom-specific resolution of the identity with a truncated Coulomb operator \cite{Bussy2024} are all viable approximation methods that can be considered for future development within the framework of RBSs.
	All these schemes act on top of, or in place of, an exact evaluation of the four-centre ERIs, which is the benchmark that is implemented in this study.
	To do so, a three-pronged approach has been chosen for the four-centre ERIs evaluation, so that the superlattice route is contrasted with the sum over pair images, as in the CRYSTAL code~\cite{Saunders1992}, and with the lattice sums split between real and reciprocal space, as for the four-centre 
	periodic Gaussian integrals of Ref~\cite{Sun2023}.
	The cost of the pair-image route is set by the number of images of each pair density, which is largest for diffuse functions, 
thus making RBSs an attractive contender to plane waves.
	For RBSs one has that the ERI becomes a modular convolution on a finite grid, whose cost depends on the commensurability indices of the basis but not on the cell volume. 
	If the structure factor form is instead used, the cost is given by a table look-up instead of a sum over images at each reciprocal lattice vector.
	
	The article is structured as follows: sec.~\ref{sec:gen} recalls the definition of RBSs and the product formula, which leads to the superlattice form of the ERIs derived in sec.~\ref{sec:ERI}; the computational implementation is reported in sec.~\ref{sec:Impl}, and the results are compared in sec.~\ref{sec:ResDisc}.
	The conclusions are given in sec.~\ref{sec:cncl} with app.~\ref{app:proofs} summarising some derivations and with the matrix elements for higher angular momentum collected in app.~\ref{app:highl}.

\section{Theory}
\subsection{Riemann-Bloch states}\label{sec:gen}
	In this section the construction of RBSs is summarised and their connection to periodised Gaussians highlighted thanks to the Bloch-Floquet transform.
	Throughout, boldface characters refer to the Cartesian coordinate system and underlined variables are understood to be vectors in the crystal coordinate reference.
	Matrices are set in boldface character: 
	the basis vectors of the unit cell are given by the columns of $\TT$ in Cartesian components, the transformation $\bx=\TT\uc$ maps conventional crystal to Cartesian coordinates, and $V=|\det\TT|$ is the unit cell volume, the metric tensor is given by the Gram matrix $\GG={}^t\TT\TT$ which defines the period matrix of the $\vartheta$-functions $\OO = \frac{\ii \beta}{\pi} \GG$, $\beta$ is the GTO broadening.
	For the wavevectors $\uk$ the chemists' notation is employed, with entries in conventional reciprocal coordinates, so that a lattice translation $\un\in\Z^3$ carries the Bloch phase $e^{2\pi\ii\un\cdot\uk}$; wavevectors transform to  their Cartesian counterparts by contravariant transformations $\bkap={}^t\TT^{-1}\uk$.

	Riemann $\vartheta$-functions with characteristics are defined by the lattice sum:
\begin{equation}
\ratthe{\ua}{\ub}(\uz|\OO)=\sum_{\un\in\Z^g}e^{\ii\pi(\un+\ua)\cdot\OO(\un+\ua)}\,e^{2\pi\ii(\un+\ua)\cdot(\uz+\ub)},
\label{eq:ratthe}
\end{equation}
with $\OO$ in the Siegel upper half space since it is purely imaginary with $\Im\OO=\beta\GG/\pi$ positive definite; here the genus $g=3$ unless stated otherwise.
	When both characteristics $\ua= \ub =\zz$ the notation $\vartheta(\uz|\OO)$ is adopted for the Riemann $\vartheta$-function.

	A Cartesian Gaussian $G^{(\bl,\beta)}(\bm y)=y_1^{\ell_1}y_2^{\ell_2}y_3^{\ell_3}e^{-\beta|\bm y|^2}$ centred at the Wyckoff position $\uw$ generates the (unnormalised) Riemann-Bloch state (RBS)~\cite{Maggio2025}:
\begin{equation}
\phi^{(\bl)}_{\uk}(\uc|\uw,\beta)=\sum_{\un\in\Z^3}e^{2\pi\ii\un\cdot\uk}\,G^{(\bl,\beta)}\big(\TT(\uc-\un-\uw)\big).
\label{eq:rbs}
\end{equation}
For $\bl=\bzero$ ($s$-type constituent GTOs) the lattice sum can be expressed in closed form as a $\vartheta$-function:
\begin{equation}
\phi^{(\bzero)}_{\uk}(\uc|\uw,\beta)=e^{\ii\pi(\uc-\uw)\cdot\OO(\uc-\uw)}\,\vartheta\big(\uk-\OO(\uc-\uw)\big|\OO\big)
=e^{\ii\pi\uc\cdot\OO\uc}\,e^{-2\pi\ii\uw\cdot\uk}\,\ratthe{\uw}{\zz}(\uk-\OO\uc|\OO).
\label{eq:rbs-theta}
\end{equation}
The following properties are verified for RBSs as immediately obvious from the lattice sum definition in Eq.~\eqref{eq:rbs}:
\begin{enumerate}[(i)]
\item{$\phi_{\uk}(\uc+\um)=e^{2\pi\ii\um\cdot\uk}\phi_{\uk}(\uc)$ for $\um\in\Z^3$ (Bloch condition); \label{cond:Bloch}}
\item{$\phi_{\uk+\ug}=\phi_{\uk}$ for $\ug\in\Z^3$ (invariance w.r.t. reciprocal lattice vector translations);\label{cond:recLatt}}
\item{$\phi_{\uk}(\uc|\uw+\um)=e^{-2\pi\ii\um\cdot\uk}\phi_{\uk}(\uc|\uw)$ (invariance w.r.t. choice of the unit cell origin);\label{cond:UCinvrc}}
\item{$\overline{\phi}_{\uk}=\phi_{-\uk}$ (time reversal, implied by reality of the periodised Gaussians), \label{cond:TR}}
\end{enumerate}
with overbar denoting complex conjugation.

	Bloch states of angular momentum $\bl > \bzero$ can be defined thanks to the action of a ladder operator $\hat R_i=\big(\TT(\uc-\uw)\big)_i-\frac{1}{2\pi\ii}\D_i$, where $\D_i=D_{\langle\bm e_i \TT |}$ is the directional derivative along the vector $\langle\bm e_i\TT |$, which allows to recover $\hat R_i\,\phi^{(\bl)}_{\uk}(\uc|\uw,\beta)=\phi^{(\bl+\bm e_i)}_{\uk}(\uc|\uw,\beta)$.
	This can be shown as follows: acting on the $\un$-th term of Eq.~\eqref{eq:rbs}, $-\frac{1}{2\pi\ii}\D_i$ multiplies it by $-(\TT\un)_i$, so $\hat R_i$ multiplies it by $\big(\TT(\uc-\uw-\un)\big)_i$, which raises the corresponding exponent of the Cartesian monomial by one.
Since $\uc$ and $\uk$ correspond to the imaginary and real components of an independent complex variable $\uz = \uk - \OO \uc$, the $\hat R_i$s commute with one another and therefore:
\begin{equation}
\phi^{(\bl)}_{\uk}=\prod_{i=1}^3\hat R_i^{\ell_i}\,\phi^{(\bzero)}_{\uk}
=\sum_{\bm s\le\bl}\binom{\bl}{\bm s}\prod_{i=1}^{3}\big(\TT(\uc-\uw)\big)_i^{\ell_i-s_i}\Big(-\frac{1}{2\pi\ii} \D_i\Big)^{s_i}\phi^{(\bzero)}_{\uk},
\label{eq:binom}
\end{equation}
with the shorthand notation $\binom{\bl}{\bm s}=\prod_i\binom{\ell_i}{s_i}.$ 
	The Bloch property and the independence of the origin hold term by term in Eq.~\eqref{eq:rbs}, and hence for every $\bl$ (see app.~\ref{app:induction} for a proof).

Given that Eq.~\eqref{eq:binom} provides a closed form expression for RBSs of higher angular momentum, I am going to focus the discussion on $s$-type states, with the matrix elements for $|\bl| > 0$ being reported in Appendix \ref{app:highl}.

To clarify the mathematical structure underpinning the superlattice construction that forms the innovative aspect of the algorithm proposed here, some results adapted from ref.~\citenum{Mumford1983} are reported next.

\subsection{Quasi-periodic functions of integer weight}\label{sec:ring}

	RBSs are a very natural set up for the description of the electronic structure: their modular component conveys information on topological invariants\cite{Maggio2026} and for $\bl = \bzero$ one has that $\vartheta$-functions form a basis of the vector space of quasi-periodic functions. 
	For a fixed $\OO$ in the Siegel upper half space one defines:
\begin{definition}[Quasi-periodic function]
An entire function $f:\C^g\to\C$ is quasi-periodic of weight $l\in\mathbb N$ if, for all $\um\in\Z^g$,
\begin{align}
f(\uz) = f(\uz +\um), \; f(\uz) = e^{\ii \pi l \um \cdot \OO \um} \, e^{2 \pi \ii l \um \cdot \uz} \, f(\uz + \OO \um).
\label{eq:qpdcity}
\end{align}
\end{definition}
A key consequence is that the Fourier series has form
\begin{align}
f_C (\uz)= \sum_{\un \in \Z^g} C(\un) e^{\ii \pi l^{-1} \un \cdot \OO \un } \, e^{2 \pi \ii \un \cdot \uz}
\label{eq:FSweightl}
\end{align}
with the characteristic function $C (\un)$ being constant on cosets of the sublattice $l \Z^g$.
	To show that the expression for the Fourier series implies quasi-periodicity of the function it is sufficient to evaluate: 
\begin{align}
f_C(\uz +\um) & = \sum_{\un \in \Z^g} C(\un) e^{\ii \pi l^{-1} \un \cdot \OO \un } \, e^{2 \pi \ii \un \cdot (\uz + \um)} = f_{C}(\uz) \\
f_C(\uz +\OO \um) & = \sum_{\un \in \Z^g} C (\un) e^{\ii \pi l^{-1}(\un + l \um) \cdot \OO(\un + l \um)} \, e^{2 \pi \ii (\un + l \um) \cdot \uz} \, e^{-\ii \pi l \um \cdot \OO \um} \, e^{- 2 \pi \ii l \um \cdot \uz} \nonumber \\
& = \sum_{\un' \in \Z^g} C(\un' - l \um) e^{\ii \pi l^{-1} \un' \cdot \OO \un' } \, e^{2 \pi \ii \un' \cdot \uz}\, e^{-\ii \pi l \um \cdot \OO \um} \, e^{- 2 \pi \ii l \um \cdot \uz}
\end{align}
but since $C(\un) = C(\un + l \ue_k)$ for $k \in \{ 1, \dots , g\}$ it follows that $f_C(\uz + \OO \um) = f_C(\uz) \, e^{-\ii \pi l \um \cdot \OO \um} \, e^{- 2 \pi \ii l \um \cdot \uz}$ and so both conditions in Eq.~\eqref{eq:qpdcity} are met.

	By decomposition of the lattice in Eq. \eqref{eq:FSweightl} as $\Z^g \cong \Z^g/ l\Z^g + l \Z^g$ it is possible to write a quasi-periodic function as a finite linear combination of $\vartheta$-functions:
\begin{align}
f_C(\uz) &= \sum_{\unu \in \Z_l^g} C(\unu) \sum_{\umu \in l \Z^g} e^{\ii \pi l^{-1} (\umu + \unu) \cdot \OO (\umu + \unu)} \, e^{2 \pi \ii (\umu + \unu) \cdot \uz} \nonumber \\
& = \sum_{\unu \in \Z_l^g} C(\unu)  \sum_{\un \in \Z^g} e^{\ii \pi (\un + l^{-1}\unu) \cdot l \OO (\un + l^{-1} \unu)} \, e^{2 \pi \ii (\un + l^{-1}\unu) \cdot l \uz} = \sum_{\unu \in \Z_l^g} C(\unu) \, \ratthe{l^{-1}\unu}{\zz}(l \uz| l \OO)
\end{align}
These functions form a vector space $\mathcal R_l(\OO)$, and the multipliers in~\eqref{eq:qpdcity} are such that a product of functions of
weights $l_1$ and $l_2$ has weight $l_1+l_2$: $\mathcal R(\OO)=\bigoplus_l\mathcal R_l(\OO)$ is thus a graded ring.
	Using Riemann $\vartheta$-relations one can work out the multiplication table of the ring of quasi-periodic functions of weight $l$ in terms of these basis functions; by combining such multiplication with a change of basis one obtains proposition 6.4 in Mumford\cite{Mumford1983} that is crucial for the efficient evaluation of the ERIs.
	In particular: the product of two basis functions of weights $n_1$ and $n_2$ expands in the basis of weight $n=n_1+n_2$ as:
\begin{align}
\ratthe{\ua/n_1}{\zz}(\uz_1|n_1 \OO) \ratthe{\ub/n_2}{\zz}(\uz_2|n_2 \OO) = &\sum_{\unu \in (\Z/n\Z)^g} \ratthe{\frac{1}{n}(n_1 \unu +\ua +\ub)}{\zz}(\uz_1 + \uz_2 | n \OO) \times \nonumber \\
 & \times \ratthe{\frac{1}{n_1 n_2n}(n_1 n_2\unu +n_2\ua -n_1\ub)}{\zz}(n_2\uz_1 - n_1\uz_2 |n_1 n_2 n \OO).
\label{eq:mumford}
\end{align}

	The product formula for Riemann $\vartheta$-functions is of central importance for the development of an efficient computational implementation of the ERIs.
	Indeed, one has that the modular component of a RBS with exponent  $\beta=n\beta_0$ is $\ratthe{\uw}{\zz}(\uk + n \ux|n \OOz)$
with $\ux=-\OOz \uc$ and $\OOz=\ii\beta_0\GG/\pi$.
	This expression matches the definition above for a function of weight $n$ with respect to $\OOz$, up to a characteristic function of the lattice. 		
	The chief consequence is that the product of two RBSs with exponents, let's say $n_1\beta_0$ and $n_3\beta_0$, can be expressed as a finite linear combination of RBSs defined with respect to the common superlattice $\OOz$ and featuring $\vartheta$-functions of weight $n_1+n_3$.
	The underlying assumption for this expression to hold is that the two period matrices have to be integer multiples of a common $\OOz$, which defines the \textit{electronic superlattice}.
	This assumption is always verified: as the basis set exponents can be regarded as variational parameters, there is no reason to assume that their ratio has to be a fixed irrational number, and even in such case, its value can be approximated by a rational number to arbitrary precision.
	In practice, for the superlattice route to be convenient from the computational standpoint, the weight values should not be excessively large, it thus makes sense to define a commensurate basis as follows:

\begin{definition}[Commensurate basis]
A set of primitive Gaussians is commensurate if every exponent is an integer multiple of one unit, $\beta=n\beta_0$ with $n$ the commensurability index, and the same $\beta_0$ for all atoms of the crystal.
	Equivalently all period matrices have to be integer multiples of $\OOz=\ii\beta_0\GG/\pi$.
\end{definition}

	In the following I will make use of commensurate bases for the test systems studied by snapping the exponents to sensible ratios of a given $\beta_0$; this approach is reminiscent of even-tempered basis for solid state calculations employed by Gr\"uneich and He\ss \cite{Grueneich1998}, but here it is consistently dictated by the product rules of Riemann $\vartheta$-functions.
	The systematic material dependent basis set optimisation is left for future implementation in the code $\mathtt{BandITS}$ (Band Interpolation and Topology Suite) of forthcoming release.

\subsection{Product formula for RBSs}
RBSs are a versatile tool for electronic structure algorithms since they allow to combine different representations in one unified framework.
For the evaluation of one-body operators matrix elements it is convenient to make contact with the periodised Gaussian representation first, and then retrieve the corresponding expressions in the $\vartheta$-function formalism.
 The functions entering a matrix element are labelled $1,2,3,4$, and the same digit labels their exponent, Wyckoff position, wavevector, angular momentum and commensurability index.

\begin{lemma}[Unfolding for RBSs]\label{lem:unfold}
Let $\hat O$ be an operator that commutes with lattice translations. 
	Then:
\begin{multline}
\langle\phi^{(\bl_1)}_{\uk}(\cdot|\uw_1,\beta_1)|\hat O|\phi^{(\bl_2)}_{\uk}(\cdot|\uw_2,\beta_2)\rangle_{\mathcal{U}}\\
=\sum_{\uh \in \Z^3} e^{2 \pi \ii \uh \cdot \uk} \int_{\R^3} d^3 \bx \; G^{(\bl_1,\beta_1)}\big( \bx - \TT\uw_1\big) \, \hat{O} \,G^{(\bl_2,\beta_2)}\big(\bx - \TT(\uw_2 +\uh)\big),
\end{multline}
with $\mathcal{U} = [0,1 )^3$ the unit cell.
\end{lemma}

\begin{proposition}[Gaussian product theorem]
\label{prop:GaussProd}
Following ref.\citenum{Helgaker2000} (among others) the product of two Gaussians can be written in terms of the center of charge with $\beta_{12}=\beta_1+\beta_2$ and centroid $\uP_{\uh}=(\beta_1\uw_1+\beta_2(\uw_2+\uh))/\beta_{12}$, and another Gaussian with reduced exponent $\mu_{12}=\beta_1\beta_2/\beta_{12}$, with center at the relative vector
$\bR_{\uh}=\TT (\uw_1-\uw_2-\uh)$:
\begin{align}
e^{-\beta_1|\bx-\TT\uw_1|^2}e^{-\beta_2|\bx-\TT(\uw_2+\uh)|^2}=e^{-\mu_{12}|\bR_{\uh}|^2}e^{-\beta_{12}|\bx-\TT\uP_{\uh}|^2}.
\end{align}
\end{proposition}
The counterpart with periodised Gaussians can take advantage of the superlattice construction highlighted before.
\begin{proposition}[Periodised Gaussians product theorem]\label{prop:pgpt}
Let $\beta_0$ define the electronic superlattice through the period matrix $\OOz$ and consider the product of two $s$-type RBSs with exponents $\beta_1=n_1\beta_0$ and $\beta_3=n_3\beta_0$, respectively.
	Then their product can be expressed as a linear combination of terms summed over coset representatives of the sublattice $m_1 \Z^3$, with $m_1=n_1+n_3$.
	The expression for such coset expansion reads:
	\begin{equation}
\overline{\phi^{(\bzero)}_{\uk_1}(\uc|\uw_1,\beta_1)}\;\phi^{(\bzero)}_{\uk_3}(\uc|\uw_3,\beta_3)
=\sum_{\unu\in\Zm {m_1} } C_{\uq}(\unu)\;\phi^{(\bzero)}_{\uq}(\uc|\ual_{\unu},\beta_{13}),
\label{eq:pgpt}
\end{equation}
with $\beta_{13}=m_1\beta_0$, $\ual_{\unu}=\frac{1}{m_1} (n_1\uw_1+n_3(\uw_3+\unu))$ and $\uq=\uk_3-\uk_1$.
	The coset characteristic functions correspond to the periodised Gaussians centred at $\Delta\uw_1=\uw_3-\uw_1$ and with broadening $\mu_{13}=n_1n_3\beta_0/m_1$:
\begin{align}
C_{\uq}(\unu)&=\sum_{\uj\in\Z^3}e^{2\pi\ii(\unu+m_1 \uj)\cdot\uk_3}\,e^{-2\pi\ii n_3\uj\cdot\uq}\,e^{-\mu_{13}|\TT(\unu+m_1\uj+\Delta\uw_1)|^2}
\label{eq:Cnu-sum}\\
&=e^{-2\pi\ii\Delta\uw_1\cdot\uk_3}\,e^{2\pi\ii\frac{n_3}{m_1}(\unu+\Delta\uw_1)\cdot\uq}\;
\ratthe{\frac{1}{m_1}(\unu+\Delta\uw_1)}{\zz}\big(n_1\uk_3+n_3\uk_1\,\big|\,n_1n_3m_1\OOz\big).
\label{eq:Cnu}
\end{align}
\end{proposition}

	It is easy to show that Eq.~\eqref{eq:pgpt} is the direct extension of  Eq.~\eqref{eq:mumford} to RBSs: the Bloch state $\phi_{\uq}(\cdot|\ual_{\unu},\beta_{13})$ corresponds to the first term in \eqref{eq:mumford} of period $m_1\OOz$, i.e.\ exponent $\beta_{13}=\beta_1+\beta_3$; whereas the characteristic function $C_{\uq}(\unu)$ is the second term (of period $n_1n_3m_1\OOz=m_1^2\cdot\ii\mu_{13}\GG/\pi$), which is independent of the spatial coordinate, exactly as the prefactor $e^{-\mu_{13}|\TT(\uw_1-\uw_3)|^2}$ of the molecular Gaussian product theorem.

	If the Gaussian broadenings do not have a rational ratio, the centroids $\uP_{\uh}=(\beta_1\uw_1+\beta_3(\uw_3+\uh))/\beta_{13}$ of the image pairs are dense modulo $\Z^3$ and no finite fold exists: the pair density is the infinite sum over $\uh$, which is the pair-image route~\cite{Pisani1988}. 
	Conversely, unfolding the cosets in Eq.~\eqref{eq:Cnu-sum} recovers that sum term by term, so the two routes coincide for a commensurate basis.

\subsection{One-body matrix elements}
\label{sec:oneel}
In this section the expressions for the one-body matrix elements of the $s$-type RBSs are reported.
Thanks to Lemma \ref{lem:unfold}, it is possible to express the matrix elements as Gaussian integrals featuring the product of $G_1$ and $G_2$ centred respectively at $\TT\uw_1$, and at $\TT(\uw_2+\uh)$.
The notation for the charge centre and the reduced exponents and the respective centroids follows Proposition \ref{prop:GaussProd}.

\subsubsection{Overlap and Kinetic energy}\label{sec:kin}
The expression for the overlap function can be derived by applying the unfolding Lemma~\ref{lem:unfold} and recasting the resulting lattice summation in closed form thanks to Eq.~\eqref{eq:ratthe}.
For $s$-type RBSs the results reads as:
\begin{align}
 S_{12}(\uk)=(\pi/\beta_{12})^{3/2}e^{-2\pi\ii (\uw_2-\uw_1)\cdot\uk} \, \ratthe{\uw_2-\uw_1}{\zz}(\uk|\OO_\mu),
 \end{align}
 which immediately conveys information about the overlap matrix elements: the overlap is the product of an entire function (when the RBSs are centred on the same Wyckoff position the Riemann $\vartheta$-function takes real values on the real axis) modulated by a Bloch phase that depends on the wavevector and the difference in Wyckoff positions $\Delta \uw = \uw_2 - \uw_1$.
 The generalisation to $\bl \neq \bzero$ is given in Eq.~\eqref{eq:Sgen}.

The kinetic energy operator $\hat T=-\frac12\nabla^2_{\bx}$ can be expressed in crystal coordinates thanks to the metric tensor $\GG$ and the Laplacian can thus be written as $\sum_i\D_i^2=\partial_{\uk}\cdot \GG \,\partial_{\uk}$.
Then the molecular result
$\langle G_1|\hat T|G_2\rangle=\mu(3-2\mu R^2)(\pi/\beta_{12})^{3/2}e^{-\mu R^2}$ and Lemma~\ref{lem:theta} give
\begin{align}
T_{12}(\uk)&=\Big(\frac{\pi}{\beta_{12}}\Big)^{3/2}\mu\,e^{-2\pi\ii (\uw_2-\uw_1)\cdot\uk}\Big[3+\frac{\mu}{2\pi^2}\,
\partial_{\uk}\!\cdot\!\GG\,\partial_{\uk}\Big]\ratthe{\uw_2-\uw_1}{\zz}(\uk|\OO_\mu)\nonumber\\
&=\Big(\frac{\pi}{\beta_{12}}\Big)^{3/2}\mu\,e^{-2\pi\ii (\uw_2-\uw_1)\cdot\uk}\big(3+2\mu\partial_\mu\big)
\ratthe{\uw_2-\uw_1}{\zz}(\uk|\OO_\mu),
\label{eq:kin_ss}
\end{align}
the second form following from the heat equation $\partial_\mu\vartheta=(4\pi^2)^{-1}\sum_i\D_i^2\vartheta$
for $\OO_\mu=\ii \mu\GG/\pi$.

The generalisation to higher angular momentum RBSs is given in Eq.~\eqref{eq:Tgen} and it has been compared against $\frac12\int_\mathcal{U}\nabla\bar\phi_1\cdot\nabla\phi_2$
computed numerically on a $40 \times 40 \times 40$ uniform grid for a triclinic unit cell at generic wavevectors and Wyckoff positions, the difference between the two is not bigger than $3\times10^{-16}$.

\subsubsection{Electron--nucleus attraction}\label{sec:vne}
The electron-nuclear attraction is the first term in the Hamiltonian where the use of RBSs allows to gather a different stanpoint for the characterisation of the matrix elements.
	Starting by splitting the lattice summation into orbit representatives of a given Wyckoff position $\uw_C$ where a given atom is located, one can write the electron-nuclear potential as
$V_{\rm ne}(\bx)=-\sum_C Z_C\sum_{\uL}|\bx-\TT (\uw_C+\uL)|^{-1}$.
Falling back onto the Gaussian representation of  Lemma~\ref{lem:unfold} and the
product theorem, one can express analytically the matrix element as a periodisation of the molecular case, given in terms of Boys' function:
\begin{gather}
V_{12}(\uk)=-\sum_CZ_C\sum_{\uh}e^{2\pi\ii \uh\cdot\uk}e^{-\mu|\bR_{\uh}|^2}\Big(\frac{\pi}{\beta_{12}}\Big)^{3/2}
\Psi_{\beta_{12}}\big(\TT(\uP_{\uh}- \uw_C)\big),\label{eq:Vss}\\
\Psi_{\beta_{12}}(\bQ)=\sum_{\uL}\frac{\operatorname{erf}(\sqrt{\beta_{12}}\,|\bQ-\TT \uL|)}{|\bQ-\TT \uL|}.\nonumber
\end{gather}

By using the Schwinger representation for the Coulomb potential: $r^{-1}=\frac2{\sqrt\pi}\int_0^\infty d\lambda\,e^{-\lambda^2r^2}$, the Gaussian integral gives
$(\pi/(\beta_{12}+\lambda^2))^{3/2}e^{-u^2|\bQ|^2}$ with $u^2=\beta_{12}\lambda^2/(\beta_{12}+\lambda^2)$.
If one makes $u$ the integration variable
$\lambda\mapsto u\in[0,\sqrt{\beta_{12}})$
the prefactor cancels and the summation over the sublattice generated by the Wyckoff position can be expressed in closed form:
\begin{equation}
\Psi_\rho(\TT \ua)=\frac{2}{\sqrt\pi}\int_0^{\sqrt\rho}du\;\ratthe{\ua}{\zz}\Big(\zz\Big|\frac{\ii  u^2}{\pi}\GG \Big).
\label{eq:Psitheta}
\end{equation}
As $u\to0$ the period matrix reaches the boundary of the
Siegel half space and the Riemann $\vartheta$-function approaches a cusp where it diverges.
The action of the modular Jacobi imaginary transformation (that can be obtained by Poisson summation \cite{DHoker2025}) allows to express the $\vartheta$-function in its dual form:
\begin{align}
\ratthe{\ua}{\zz}\Big(\zz\Big|\frac{\ii  u^2}{\pi}\GG \Big)=\frac{\pi^{3/2}}{Vu^3}\sum_{\ug}e^{2\pi\ii \ug\cdot\ua}
e^{-\pi^2\ug\cdot\GG^{-1}\ug/u^2},
\label{eq:jacobi}
\end{align}
whence one gathers that the $\ug=\zz$ term is responsible for the quadratic divergence as $u \rightarrow 0$.
The treatment of this divergence is reported in sec.~\ref{sec:mad}.


\subsection{ERIs}
\label{sec:ERI}
	The central quantity that one wants to efficiently implement is the four-center ERI:
	\begin{multline}
\langle 1 \, 2 | 3 \, 4 \rangle= \int
d\ur_1\int
d\ur_2\; \phi^{(\bzero)}_{-\uk_1}(\ur_1 | \uw_1 , \beta_1) \, \phi^{(\bzero)}_{-\uk_2}(\ur_2 | \uw_2 , \beta_2)\\
\times\frac{1}{|\TT(\ur_1 - \ur_2)|}\, \phi^{(\bzero)}_{\uk_3}(\ur_1 | \uw_3 , \beta_3) \, \phi^{(\bzero)}_{\uk_4}(\ur_2 | \uw_4 , \beta_4),
\label{eq:4cntrERI_phi}
\end{multline}
	where $\phi_{-\uk}=\overline{\phi}_{\uk}$ by time reversal (property~\eqref{cond:TR}).
	Using the invariance of the Bloch states with respect to the choice of the reference unit cell (conditions~\eqref{cond:Bloch} and~\eqref{cond:UCinvrc}), a simultaneous translation of $\ur_1$ and $\ur_2$ by a lattice vector $\um$ multiplies the integrand by $e^{2\pi\ii\um\cdot(\uk_3-\uk_1+\uk_4-\uk_2)}$: the ERIs of the crystal are non-zero only if the wavevectors  differ by a reciprocal lattice vector, $\uk_3-\uk_1+\uk_4-\uk_2\in\Z^3$, the integrand of Eq.~\eqref{eq:4cntrERI_phi} is then invariant under such translations.
	The integration domain with respect to $\ur_1$ can then be restricted to the unit cell, while the second integral spans the whole space (the unit cell is also the domain over which the RBSs are normalised).
	Indicating with $\uq=\uk_3-\uk_1$ and $\uq'=\uk_4-\uk_2\equiv-\uq  \mod \Z^3 $ the momentum transfer, one has  $\uq=\zz$ for the direct term, whereas exchange-type integrals have to be evaluated for generic $\uq$ values.

	By applying Proposition~\ref{prop:pgpt} to the pair densities $(1,3)$ and $(2,4)$, the generic four centre ERI in Eq.~\eqref{eq:4cntrERI_phi} reads:
	\begin{align}
	\langle 1 \, 2 | 3 \, 4 \rangle= M^2 &\sum_{\unu_1 \in \mathcal{K}_1} \sum_{\unu_2 \in \mathcal{K}_2} \sum_{\umu \in \mathcal{K}_M} C^{(13)}_{\uq}(\unu_1)\, C^{(24)}_{\uq'}(\unu_2)\, e^{2\pi\ii\umu\cdot\uq} \left\lbrace  \int_{\mathcal{U}} d\uR\, \phi^{(\bzero)}_{\zz}(\uR| \tfrac{1}{M} \uW, M\beta_0) \right\rbrace \nonumber \\
	&\times \left\lbrace \int_{\R^3} d\ur\, \frac{1}{|\TT\ur|} \phi^{(\bzero)}_{M\uq}(\ur| \tfrac{1}{M}\udel, m_1 m_2 M \beta_0) \right\rbrace
	\label{eq:4centreERI}
	\end{align}
with $\OO_0$ being the period matrix of the superlattice that contains those generated by the RBSs, namely $L_i = \Z^3 + \OO_i \Z^3$ with $i \in \{ 1,2,3,4\}$ and $\OO_i=n_i\OO_0$, $n_i$ being the commensurability index of the RBS.
	The key advantage of using the RBS representation is that the Fourier series can be expressed as a finite sum over coset representatives:
	if one defines $m_i = n_i + n_{i+2}$ for $i=1,2$, and $M = m_1 + m_2$, the summations in Eq.~\eqref{eq:4centreERI} run over the sets $\mathcal{K}_i = \Z^3/m_i\Z^3$, $\mathcal{K}_M = \Z^3/M\Z^3$ and the product RBSs are associated with period matrices $M\OO_0$ and $m_1m_2M\OO_0 = \OO_\gamma$, with $\gamma=m_1m_2M\beta_0$ for brevity.
	The new scaled coordinates $(\uR, \ur)$ pertain to the charge center $\uR = \frac{1}{M}(m_1 \ur_1 + m_2 \ur_2)$ and to the relative displacement $\ur = \frac{1}{M}(\ur_1 - \ur_2)$.
	The characteristic functions have been introduced in Proposition~\ref{prop:pgpt}, with $C^{(13)}_{\uq}(\unu_1)$ given by Eq.~\eqref{eq:Cnu} and
	$C^{(24)}_{\uq'}(\unu_2)$ obtained by the replacement $(1,3) \to (2,4)$; likewise $\ual^{(13)}_{\unu_1}$ is the centre $\ual_{\unu_1}$ of Eq.~\eqref{eq:pgpt} and $\ual^{(24)}_{\unu_2}=\frac{1}{m_2}\left(n_2\uw_2+n_4(\uw_4+\unu_2)\right)$.
The weighted characteristics entering the RBSs on the r.h.s. of Eq.~\eqref{eq:4centreERI} are given by:
\begin{align}
\udel &= \ual^{(13)}_{\unu_1} - \ual^{(24)}_{\unu_2} + \umu, \; \;
\uW = m_1(\ual^{(13)}_{\unu_1} + \umu) + m_2 \ual^{(24)}_{\unu_2}.
\end{align}

To digest the expression in Eq.~\eqref{eq:4centreERI} it helps to evaluate the spatial integrals analytically.
	The one over the unit cell follows immediately once the definition for the RBS in Eq.~\eqref{eq:rbs} is inserted, $\int_{\mathcal{U}}d\uR\,\phi^{(\bzero)}_{\zz}(\uR|\tfrac1M\uW,M\beta_0)=\big[\det(-\ii M\OO_0)\big]^{-1/2}$,  while for the second term the Schwinger representation $|\TT\ur|^{-1}=\frac{2}{\sqrt\pi}\int_0^\infty d\lambda\,e^{-\lambda^2|\TT\ur|^2}$ is employed again for the Coulomb potential.
	Then, the ERI can be written as:
	\begin{align}
	\langle 1 \, 2 | 3 \, 4 \rangle= \mathcal{N} \sum_{\unu_1, \unu_2 , \umu} C^{(13)}_{\uq}(\unu_1)\, C^{(24)}_{\uq'}(\unu_2)\, e^{2\pi\ii\umu\cdot\uq}\,e^{-2\pi\ii\udel\cdot\uq} \int_0^{\infty} d\lambda \, f(\lambda) \, \ratthe{\udel/M}{\zz}\big(M\uq\,\big|\, \overline{\OO}(\lambda)\big)
	\label{eq:eri_lambda}
	\end{align}
	where $\overline{\OO}(\lambda)$ is the period matrix corresponding to the combined broadening $u^2 = \frac{\gamma \lambda^2}{\gamma + \lambda^2}$, in other words: $\overline{\OO}(\lambda) = \OO_\gamma (\OO_\gamma + \OO_\lambda)^{-1} \OO_\lambda = \frac{\ii u^2}{\pi}\GG$, with $\OO_\lambda=\frac{\ii\lambda^2}{\pi}\GG$.
	The remaining terms collect the result of the Gaussian integrals:
	$\mathcal{N}= \frac{2}{\sqrt{\pi}}\,M^2\left[\det(-\ii M\OO_0) \right]^{-\frac{1}{2}}$ and $f(\lambda) = \left[\det(-\ii (\OO_\lambda + \OO_\gamma)) \right]^{-\frac{1}{2}}$.
	The $\vartheta$-function is evaluated at the wavevector $M\uq$ of the relative RBS, and the two phases combine into $e^{2\pi\ii\umu\cdot\uq}e^{-2\pi\ii\udel\cdot\uq}=e^{-2\pi\ii\ua\cdot\uq}$, where $\ua = \ual^{(13)}_{\unu_1} - \ual^{(24)}_{\unu_2}$ does not depend on $\umu$.

	The summation over the coset representatives of $M \Z^3$ can be swapped with the integral over the coupling constant $\lambda$, since the sum is finite and the integral is linear.
	Then one has that the inner summation collapses into a single $\vartheta$-function:
	\begin{align}
	\sum_{\umu \in \mathcal{K}_M} \ratthe{(\ua + \umu) /M}{\zz}\big(M\uq \, \big| \, \overline{\OO}(\lambda)\big) = \ratthe{\ua}{\zz} \left(\uq \,  \Big| \, \frac{1}{M^2} \overline{\OO}(\lambda) \right).
	\label{eq:mucollapse}
	\end{align}
	This can be shown as follows: using the definition in Eq.~\eqref{eq:ratthe} one writes
	\begin{align}
	\sum_{\umu \in \Zm M}\ratthe{\frac{1}{M}(\ua +\umu)}{\zz}\big(M\uq \,\big|\, \overline{\OO}(\lambda)\big) &= \sum_{\umu \in \Zm M} \sum_{\un \in \Z^3} e^{\ii \pi (\ua + M \un + \umu) \cdot \frac{1}{M^2} \overline{\OO}(\lambda) (\ua + M \un + \umu)}\nonumber\\
	&\quad\times e^{2\pi\ii(\ua+M\un+\umu)\cdot\uq},
	\end{align}
	which can be recombined into a single $\vartheta$-function by noticing that the combined index $\uj = M\un + \umu$ spans $\Z^3$.
	The integral over the coupling constant is brought into closed form by the change of variable $\lambda\mapsto u$, for which $f(\lambda)\,d\lambda=\big[\det(-\ii\OO_\gamma)\big]^{-1/2}du$ with $u\in[0,\sqrt\gamma)$, followed by the rescaling $u\to Mu$. 
	Including the phase factor, this defines the Bloch-periodic Coulomb kernel
	\begin{equation}
\Psi_{\rho,\uq}(\TT\ua)=\frac{2}{\sqrt\pi}\int_0^{\sqrt{\rho}}du\;e^{-2\pi\ii\ua\cdot\uq}\,
\ratthe{\ua}{\zz}\Big(\uq \, \Big|\, \frac{\ii u^2}{\pi}\GG\Big)
=\sum_{\uL}e^{-2\pi\ii\uL\cdot\uq}\,\frac{\operatorname{erf}\big(\sqrt\rho\,|\TT(\ua-\uL)|\big)}{|\TT(\ua-\uL)|},
\label{eq:psitheta_q}
\end{equation}
	with $\rho=\gamma/M^2=m_1m_2\beta_0/M$, which reduces to Eq.~\eqref{eq:Psitheta} for $\uq=\zz$ and satisfies $\Psi_{\rho,\uq}(\bQ+\TT\ut)=e^{-2\pi\ii\ut\cdot\uq}\,\Psi_{\rho,\uq}(\bQ)$ for $\ut\in\Z^3$.
	The ERI then reads:
	\begin{equation}
\langle1 \, 2|3 \, 4\rangle= \mathcal{N}' \sum_{\unu_1\in\Zm{m_1}}\sum_{\unu_2\in\Zm{m_2}}\!\!
C^{(13)}_{\uq}(\unu_1) \;  C^{(24)}_{\uq'}(\unu_2)\,\Psi_{\rho,\uq}\big(\TT(\ual^{(13)}_{\unu_1}-\ual^{(24)}_{\unu_2})\big),
\label{eq:sl}
\end{equation}
with $\mathcal{N}' = \frac{\sqrt{\pi}}{2}\,M\big[\det(-\ii\OO_\gamma)\big]^{-1/2}\,\mathcal{N}=(m_1m_2)^{-3/2}\big[\det(-\ii\OO_0)\big]^{-1}$ in crystal coordinates.

	At this stage of the derivation Claude (Anthropic) has made the important observation that the sums over $\unu_1$ and $\unu_2$ can be recast as a discrete convolution (see the discussion in sec.~2.3 of ref.\citenum{Gurarie1992}).
	Let us separate the contributions of the individual counters by writing $\ua = \ub + \frac{n_3}{m_1}\unu_1 - \frac{n_4}{m_2}\unu_2 = \ub + \frac{1}{L}(\ua_1 - \ua_2)$, with $\ub = \frac{1}{m_1}(n_1 \uw_1 + n_3 \uw_3) - \frac{1}{m_2}(n_2 \uw_2 + n_4 \uw_4)$ and the counters $\ua_1=L\frac{n_3}{m_1}\unu_1$, $\ua_2=L\frac{n_4}{m_2}\unu_2$.
	Then the convolution grid can be constructed by defining $g_i = \gcd(n_i, m_i)$ and $L = \mathrm{lcm}(\frac{m_1}{g_1},  \frac{m_2}{g_2})$, with the parameter $L$ taking a distribution of values depending on the commensurability indices of the quartet and reaching the maximum value of $\frac{m_1}{g_1} \cdot \frac{m_2}{g_2}$ if the factors are coprime.
	The maximum value of $L$ for a given basis set defines the \textit{convolution length} as the characteristic $\ua$ takes values in $\ub + \frac{1}{L}\Z^3 \mod \Z^3$.
	In sec. \ref{sec:mcf} the dependence of the computational cost on the convolution length will be discussed, for the full convolution form of the ERIs that is now derived.

	Since the Coulomb kernel is Bloch-periodic, only the residues of the counters modulo $L$ matter, and it is possible to define on $\ZL$ the folded weights of the characteristic functions by collecting the values of the counters $\unu_i$ that are congruent to the convolution variables $\ux$ and $\uy$:
\begin{equation}
A_1(\ux)=\sum_{\unu_1 \in \mathcal{K}_1 |\ua_1\equiv\ux}C^{(13)}_{\uq}(\unu_1) \, e^{-2\pi\ii\uq\cdot\ua_1/L}, \quad
A_2(\uy)=\sum_{\unu_2 \in \mathcal{K}_2 |\ua_2\equiv\uy}C^{(24)}_{\uq'}(\unu_2) \, e^{2\pi\ii\uq\cdot\ua_2/L}.
\end{equation}
Introducing the convolution kernel, i.e.\ the lattice-periodic part $\Phi_{\rho,\uq}(\ua)=e^{2\pi\ii\uq\cdot\ua}\,\Psi_{\rho,\uq}(\TT\ua)$ of the kernel in Eq.~\eqref{eq:psitheta_q} sampled on the grid,
\begin{align}
K(\ux)=\Phi_{\rho,\uq}\Big(\ub+\frac{\ux}{L}\Big),
\end{align}
one gets to the modular convolution form for the ERIs:
\begin{align}
\langle1 \, 2|3 \, 4\rangle&=\mathcal{N}' \, e^{-2\pi\ii\uq\cdot\ub}\sum_{\ux,\uy\in\ZL}A_1(\ux)\,K(\ux-\uy)\,A_2(\uy) \label{eq:convDir}\\
&=\mathcal{N}' \, \frac{e^{-2\pi\ii\uq\cdot\ub}}{L^3}\sum_{\ueta\in\ZL}\hat A_1(-\ueta)\,\hat K(\ueta)\,\hat A_2(\ueta)
\label{eq:convRec}
\end{align}
which has been expressed in direct space in Eq.~\eqref{eq:convDir} and in reciprocal space in Eq.~\eqref{eq:convRec} by taking the product of the discrete Fourier transforms $\hat F(\ueta)=\sum_{\ux}e^{-2\pi\ii\ueta\cdot\ux/L}F(\ux)$.

Unfolding both coset sums with~\eqref{eq:Cnu-sum} turns~\eqref{eq:sl} into the sum over pair images
\[
\mathcal{N}'\sum_{\uh_1,\uh_2}e^{2\pi\ii(\uh_1\cdot\uk_3+\uh_2\cdot\uk_4)}\,
e^{-\mu_{13}|\TT(\uh_1+\Delta\uw_1)|^2-\mu_{24}|\TT(\uh_2+\Delta\uw_2)|^2}\,
\Psi_{\rho,\uq}\big(\TT(\uP^{(13)}_{\uh_1}-\uP^{(24)}_{\uh_2})\big),
\]
with $\Delta\uw_i=\uw_{i+2}-\uw_i$, $\mu_{ij}=n_i n_{j}\beta_0/m_i$ and $\uP^{(i \, i+2)}_{\uh}=\frac{1}{m_i}(n_i\uw_i+n_{i+2}(\uw_{i+2}+\uh))$
the image centroids of the two pairs; the fold is exact because $\Psi_{\rho,\uq}$ is Bloch-periodic
in its argument.
The same double sum
holds for any exponents (pair-image route, sec. \ref{sec:pif}).
The two routes agree to $10^{-13}$ in a triclinic test cell for direct and exchange type integrals.

\section{Implementation}
\label{sec:Impl}
\subsection{Hartree-Fock equations}\label{sec:impl_hf}
	To gauge the efficiency of the RBSs as basis set for electronic structure calculations, the restricted HF method has been implemented for non-metallic systems (integer occupation numbers).
	In the following the self-consistent HF method will be employed exclusively to generate converged electron densities necessary for the single-point energy estimates in Fig.\ref{fig:C}.
	The implementation of the electronic superlattice route in the self-consistent cycle is postponed for future work and it is expected to provide a  computationally performant algorithm in light of the results in Figs.\ref{fig:C}-\ref{fig:B}.

	The HF implementation employs an analytical representation of the four-centre ERIs, where every matrix element is assembled from the $\uk$-independent list of pair images $(1,2,\uh)$ as the product of the respective GTOs, expanded in Hermite Gaussians as in Eq.~\eqref{eq:herm} (see app.~\ref{app:herm} for the definition of the symbols). 
	Truncation of the list of pair images is enforced when the reduced Gaussian $e^{-\mu |\bR_{\uh}|^2}$ (times the largest Hermite coefficient $|\hat E^{\bl_1\bl_2}_{\bt}(\bR_{\uh})|$ for $\bl\neq\bzero$) is smaller than a threshold parameter ($\mathsf{btol}$).

	The Coulomb kernel is decomposed in short and long range contributions, with the  global  parameter $\omega$ defined in App.~\ref{app:eri}, Eq.~\eqref{eq:uomega}, determining the Ewald decomposition in direct and reciprocal components; its value is $\omega=\max(0.3,\,2.8\,V^{-1/3})$\,bohr$^{-1}$.
	In particular, for diffuse pairs defined in sec.~\ref{sec:isf}, one has that the matrix element made up by two diffuse pairs has no short range component.
	 In the SCF this is the only case without a short-range part \cite{Brener1978}: every other combination of pair images is split according to Eq.~\eqref{eq:ERIsplit}, in an approach that borrows from the Sharma and Beylkin \cite{Sharma2021} strategy for two-center Gaussian integrals.
	 The ERI route timed in sec.~\ref{sec:ResDisc} follows instead the rule of sec.~\ref{sec:isf}, where one diffuse pair is enough to send a quadruple to reciprocal space.

	The computational routes compared in sec.~\ref{sec:ResDisc} form the direct and exchange type integrals according to the usual definitions:
\begin{equation}
V^{J}_{ij}(1 \, 3,2 \, 4)=\langle 1({\uk_i})\, 2({\uk_j}) | 3({\uk_i}) \, 4({\uk_j})\rangle,\qquad
V^{K}_{ij}(1 \, 3,2 \, 4)=\langle 1({\uk_i})\, 2({\uk_j}) | 3({\uk_j}) \, 4({\uk_i})\rangle,
\label{eq:blocks}
\end{equation}
for all primitive RBSs $1, \dots, 4$.
The solution of the generalised eigenvalue problem\cite{Szabo1989} over that basis $\mathbf{FC}=\mathbf{SC\varepsilon}$ leads to the definition for the density matrix $\mathbf{D}(\uk)=2\,\mathbf{C}_{\rm occ}(\uk) \mathbf{C}_{\rm occ}(\uk)^\dagger$ that will be required for the evaluation of the direct and exchange components of the two-particle energy.
The Bloch state occupation is established with respect to the Fermi energy, $\varepsilon_F$, which is where the number of states reaches $\tfrac{1}{2}N_e$, $N_e$ being the number of electrons in the unit cell.
The HF matrix gets updated during the self-consistent cycle using the DIIS algorithm \cite{Pulay1980, Pulay1982} until convergence with respect to the energy $|\Delta E| < \mathsf{etol}$ and the Pulay commutator error vector $\max |\mathbf{e}|< \mathsf{dtol}$ is met.

	The description of the various computational routes is reported next, after specifying the treatment of the Coulomb singularity that is common to them all.

\subsection{Regularised Coulomb kernel}
\label{sec:mad}

	The use of RBSs for the description of electronic structure allows a really transparent interpretation of the Coulomb singularity as the cusp at the boundary of the Siegel upper half space, as noted in Eq.~\eqref{eq:jacobi}.
	The uniform Coulomb potential $\pi^{3/2}/(Vu^3)$ therein is counteracted exactly by the corresponding terms in the interelectron and internuclear potentials in a charge neutral system.
	To evaluate the latter the elegant definition of the Madelung constant given by Borwein, Borwein and Taylor \cite{Borwein1985} is employed.
	By applying the method of expanding cubes, the Madelung constant is defined (up to a sign) as the Epstein zeta function of the complex variable $s$:
\begin{align}
	d_3(2s) =  Z_{\Z^3}(s;\uv)	= \sum_{\un \in  \Z^3 \setminus \{\zz \}} e^{2 \pi \ii \un \cdot \uv} \frac{1}{|\un \cdot \GG \un|^s}
\end{align}
	where the phase factor $\uv$ is instrumental for describing different charge distributions, in particular $\uv =\frac{1}{2} \underline{1}$  describes a lattice of alternating point charges and  $\uv = \zz$ corresponds to the case of a single charge interacting with its repeated images.
	The key identity that allows an expedite (and univocal) evaluation of the Madelung constant is the analytical continuation via the Mellin transform:
	\begin{align}
	\frac{1}{\pi^s} \Gamma(s) Z_{\Z^3}(s; \uv) = \int_0^{\infty} \frac{dt}{t} \, t^s \left[\vartheta(\uv|\ii t \GG) -1\right].
	\end{align}
	By replacing the dual expression for the Riemann $\vartheta$-function in Eq.~\eqref{eq:jacobi} and splitting the Mellin integral at $t_0$ one obtains:
	\begin{align}
\pi^{-s}\Gamma(s)\,Z_{\Z^3}(s; \zz)
&=\sum_{\un \in  \Z^3 \setminus \{ \zz \} }\int_{t_0}^{\infty}e^{-\pi t \un \cdot \GG \un}t^{s-1}dt \nonumber \\
& +\frac{1}{V}\sum_{\ug \in \Z^3 \setminus \{ \zz \}}\int_0^{t_0}e^{-\pi \ug \cdot \GG^{-1} \ug /t}\,t^{s-5/2}dt
+\frac{t_0^{\,s-3/2}}{V\,(s-\frac32)}-\frac{t_0^{\,s}}{s}
\label{eq:madAnal}
\end{align}
	where the pole at the origin on the r.h.s. is cancelled by the corresponding pole of the $\Gamma$ function and the pole at $\frac{3}{2}$ corresponds to the neutralising background charge distribution.
	Since the remaining terms in Eq.~\eqref{eq:madAnal} are convergent for every $s \in \C$, the Madelung constant can be evaluated by analytical continuation for the physical case with $s=\frac{1}{2}$:
	\begin{align}
	\xi\equiv-Z_{\Z^3}(\tfrac12;\zz)=\frac{2\eta}{\sqrt\pi}+\frac{\pi}{\eta^2V}-\sum_{\un \neq \zz }\frac{\operatorname{erfc}(\eta |\TT \un| )}{|\TT\un|}
-\frac{1}{\pi V}\sum_{\ug \neq \zz}\frac{e^{-\pi^2 |{^t\TT^{-1}} \ug|^2/\eta^2}}{|{^t\TT^{-1}} \ug|^2},
\label{eq:mad}
	\end{align}
	which is the usual Ewald expansion for the Madelung constant \cite{Fehske2008}  with $t_0 =\eta^2/\pi$.

The same regularisation procedure is consistently applied to the Coulomb kernels in Eqs.~\eqref{eq:Psitheta},~\eqref{eq:psitheta_q}.
	For Hartree-type integrals the kernel diverges as in Eq.~\eqref{eq:Psitheta},  and the regularised expression at any $\uq$ reads as:
\begin{multline}
\Psi^{\rm reg}_{\rho,\uq}(\bQ)=\sum_{\uL}e^{-2\pi\ii\uL\cdot\uq}\,\frac{\operatorname{erf}(\sqrt\rho\,r_{\uL})-\operatorname{erf}(u_0r_{\uL})}{r_{\uL}}
+\frac{1}{\pi V}\sum_{\ug\neq\uq}e^{2\pi\ii(\ug-\uq)\cdot\ua}\,\frac{e^{-\pi^2|\bkap_{\ug}|^2/u_0^2}}{|\bkap_{\ug}|^2}\\
-\sum_{\um\in\Z^3}\delta_{\uq, \um} \,\frac{\pi}{V}\Big(\frac{1}{u_0^2}-\frac{1}{\rho}\Big),
\label{eq:ewald_q}
\end{multline}
with $r_{\uL}=|\bQ-\TT\uL|$, $\ua=\TT^{-1}\bQ$, $\bkap_{\ug}={}^t\TT^{-1}(\ug-\uq)$ and it is independent of $0<u_0\le\sqrt\rho$ as the uniqueness of the analytical continuation guarantees.
	For $\uq=\zz$ it provides a regularisation to Eq.~\eqref{eq:Psitheta}, and it replaces $\Psi_{\rho,\uq}$ in Eqs.~\eqref{eq:sl}-\eqref{eq:convRec}.
	For exchange-type integrals the momentum transfer vector $\uq \neq \zz$ and the term $\ug=\zz$,
	behaves as $|\uq|^{-2}$, \cite{AshcroftMermin2016} and makes the sum over wavevectors singular as the momentum transfer becomes small.

On a uniform $k$-mesh of $N_k$ wavevectors, the exchange matrix is given by the contraction of the closed-shell density matrix with the ERI tensor:
\begin{equation*}
\mathrm K_{\mu \nu}(\uk)=\frac{1}{N_k}\sum_{\uk'}\sum_{\lambda \sigma}\mathrm D_{\sigma\lambda}(\uk')\,\langle \mu(\uk)\,\lambda(\uk')|\sigma(\uk')\,\nu(\uk)\rangle,
\end{equation*}
so that the momentum transfer of the pair $(\mu,\sigma)$ is $\uq=\uk'-\uk$.
At $\uk'=\uk$ the singular term is removed by the regularisation~\eqref{eq:ewald_q} together with the uniform background. 
The production calculations restore the uniform background through the Madelung constant $\xi$ of the Born--von K\'arm\'an supercell of volume $V_s=N_kV$:
\begin{align}
\mathbf{K}(\uk)=\mathbf{K}^{\mathrm{reg}}(\uk) + \xi\,\mathbf{S}(\uk) \mathbf{D}(\uk)\mathbf{S}(\uk)\ADD{,}
\label{eq:Kmad}
\end{align}
with $\mathbf S(\uk)$ the overlap matrix and $\xi$ given by Eq.~\eqref{eq:mad} for the supercell.


The regularised kernel expressions for $\bl\neq\bzero$ are collected in App.~\ref{app:vne}-\ref{app:eri}.

\subsection{Pair image form}
\label{sec:pif}
To provide a comparison against the hybrid (structure factor) routes the pair image expression\cite{Pisani1980} is implemented: this is in all effects a fall-back for the superlattice route when the basis set is not commensurate.
Indeed, for any exponents, Proposition~\ref{prop:GaussProd} applied for each electron pair density expresses it as a sum of the charge center's repeated images over the crystal lattice:
\begin{equation}
\overline{\phi^{(\bzero)}_{\uk_1}(\uc|\uw_1,\beta_1)}\;\phi^{(\bzero)}_{\uk_3}(\uc|\uw_3,\beta_3)=\sum_{\uh \in \Z^3}e^{2\pi\ii\uh\cdot\uk_3}\,e^{-\mu_{13}|\bR^{(13)}_{\uh}|^2}\,\phi^{(\bzero)}_{\uq}(\uc|\uP^{(13)}_{\uh},\beta_{13}),
\label{eq:pairdens}
\end{equation}
with $\uP^{(13)}_{\uh}=(\beta_1\uw_1+\beta_3(\uw_3+\uh))/\beta_{13}$, $\bR^{(13)}_{\uh}=\TT(\uw_1-\uw_3-\uh)$ and reduced exponent $\mu_{13}=\beta_1\beta_3/\beta_{13}$.
Folding the lattice sums for the two electron pair densities into Eq.~\eqref{eq:4cntrERI_phi} returns, 
in Cartesian units,
\begin{multline}
\langle 1\,2|3\,4\rangle=\Big(\frac{\pi^2}{\beta_{13}\beta_{24}}\Big)^{3/2}\sum_{\uh_1,\uh_2}e^{2\pi\ii(\uh_1\cdot\uk_3+\uh_2\cdot\uk_4)}\,
e^{-\mu_{13}|\bR^{(13)}_{\uh_1}|^2-\mu_{24}|\bR^{(24)}_{\uh_2}|^2}\\
\times\Psi^{\rm reg}_{\rho,\uq} \left( \TT(\uP^{(13)}_{\uh_1}-\uP^{(24)}_{\uh_2}) \right) ,
\label{eq:pairimg}
\end{multline}
with $\rho=\beta_{13}\beta_{24}/(\beta_{13}+\beta_{24})$, that for a commensurate quartet reduces to $\rho=\gamma/M^2$, and the prefactor to $\pref$.
The corresponding expression for higher angular quantum numbers is given in Eq.~\eqref{eq:eriPI}.

\subsection{Electronic superlattice}
	The main novelty offered by the use of RBSs for the evaluation of ERIs is the fact that an electronic superlattice can be defined if the basis set exponents are commensurate.
	The finite linear combination of coset representatives introduced with Proposition~\ref{prop:pgpt} is exploited in two computational implementations of the superlattice route: in sec.~\ref{sec:mcf} the expression for the full convolution in Eqs. \eqref{eq:convDir}-\eqref{eq:convRec} is given and the modular structure factors are reported in sec.~\ref{sec:sff}.
	These two implementations share the core idea of modularity, with the former depending on the convolution length $L$ introduced in sec.~\ref{sec:ERI} and the latter being instead computed per pair of RBSs entering the ERI.

\subsubsection{Modular convolution form}
\label{sec:mcf}
	Starting from the expression of the modular convolution as a product of discrete Fourier transforms in Eq.~\eqref{eq:convRec}, it is more convenient to evaluate the folded components directly from the pair images, without forming the coset weights.
	The expression for the characteristic functions' folded weights for a generic value of $\bl$ is obtained using the expansion in Hermite Gaussians in Eq.~\eqref{eq:herm}.
	The sign of the momentum transfer is accounted for by the sign $(-1)^i$ of the phase factor; for each pair $(i \, j) = (1 \, 3)$ or $(2 \, 4)$ the evaluation of the folded structure factors is carried on the grid $\Zm {l_i}$ defined by the pair convolution length $l_i = \frac{m_i}{g_i}$ and with $s_i=\frac{n_j}{g_i}$:
\begin{align}
a^{(ij)}_{\bt}(\uy)&=\sum_{\uh|\ s_i\uh\equiv\uy\ (\mathrm{mod}\ l_i)}e^{2\pi\ii\uh\cdot\uk_j}\,e^{-\mu_{ij}|\bR^{(ij)}_{\uh}|^2}\,
\hat E^{\bl_i\bl_j}_{\bt}(\bR^{(ij)}_{\uh})\,e^{(-1)^i 2\pi\ii\uq\cdot(\uP^{(ij)}_{\uh}-\uP^{(ij)}_{\zz})},\\
\hat A^{(ij)}_{\bt}(\ueta)&=\sum_{\uy\in\Zm {l_i}}e^{-2\pi\ii\ueta\cdot\uy/l_i}\,a^{(ij)}_{\bt}(\uy).
\label{eq:fold}
\end{align}
	Here $\uP^{(ij)}_{\zz}=(n_i\uw_i+n_j\uw_j)/(n_i+n_j)$, so that $\uP^{(ij)}_{\uh}-\uP^{(ij)}_{\zz}=\frac{n_j}{n_i+n_j}\uh=\frac{s_i}{l_i}\uh$.
	Unfolding the coset weights with Eq.~\eqref{eq:Ctsum} shows that $a^{(ij)}_{\bt}(\uy)$ is the Hermite-component analogue of the folded weight $A_i(\ux)$ of sec.~\ref{sec:ERI} at $\ux=(L/l_i)\uy$, and that its discrete Fourier transform on $\ZL$ is the $l_i$-point transform $\hat A^{(ij)}_{\bt}$, a function of $\ueta$ modulo $l_i$.
	With the derivative tables obtained by wavevector aliasing, the modular convolution form of the ERIs is:
\begin{equation}
\begin{aligned}\langle 1 \, 2|3 \, 4 \rangle &= \pref\,\frac{e^{-2\pi\ii\uq\cdot\ub}}{L^3}\sum_{\ueta\in\ZL}\sum_{\bt_1,\bt_2}(-1)^{|\bt_2|}
\hat A^{(13)}_{\bt_1}(-\ueta)\,\hat K_{\bt_1+\bt_2}(\ueta)\,\hat A^{(24)}_{\bt_2}(\ueta).
\end{aligned}
\label{eq:conv}
\end{equation}
	From the reciprocal form of the regularised kernel, Eq.~\eqref{eq:ewald_q} with $u_0=\sqrt\rho$, the transform of the kernel follows by aliasing, without evaluating the kernel on the grid.
	Introducing the cartesian wavevector $\bkap_{\ug}={}^t\TT^{-1}(\ug-\uq)$, the Coulomb kernel reads:
\begin{equation}
\hat K_{\bt}(\ueta)=\frac{L^3}{\pi V}\sum_{\ug\equiv\ueta\ (\mathrm{mod}\ L),\ \ug\neq\uq} (2\pi\ii\bkap_{\ug})^{\bt}\, e^{2\pi\ii\ug\cdot\ub} \, \frac{e^{-\pi^2|\bkap_{\ug}|^2/\rho}}{|\bkap_{\ug}|^2},
\label{eq:Khat}
\end{equation}
 with $\ub=\uP^{(13)}_{\zz}-\uP^{(24)}_{\zz}$ and $\rho=\gamma/M^2$ as defined in sec.~\ref{sec:ERI}.

	The kernel table is computed once per $(\rho,L,\ub,\uq)$ and shared by all quadruples with the same parameters, with the computational cost of the evaluation of Eq.~\eqref{eq:conv} growing as $L^3$ (multiplied by the number of Hermite components per pair).
	Notwithstanding the fact that the modular convolution cost does not depend on the volume of the unit cell, but it is only linked to the specific features of the basis set, its application to the slab test systems considered in sec.~\ref{sec:ResDisc} is not viable using the snapped bases in sec.~\ref{sec:CompDtls} and it might require the deployment of dedicated basis sets.
	In the interest of characterising the superlattice computational route, the structure factor form is reported next, where the Coulomb kernel is entirely evaluated in reciprocal space and the dependence on the convolution length $L$ is forsaken.


\subsubsection{Structure factor form}
\label{sec:sff}
The full convolution route collects the terms in the summation over reciprocal lattice vectors by residue classes $\mod L$.
If the aliasing in Eq.~\eqref{eq:Khat} is undone, only the structure factors get evaluated modulo the respective pair convolution length, so that the cost is set by the number of reciprocal lattice vectors, $n_g\propto V\rho^{3/2}$, instead of $L^3$.
Then, at every actual $\ug$ the ERI gets computed as:
\begin{align}
\langle1 \, 2|3 \, 4\rangle=\pref\,\frac{1}{\pi V}\sum_{\ug\neq\uq}\frac{\hat\rho^{(13)}(\ug)\,\hat{\rho}^{(24)}(\ug)}{|\bkap_{\ug}|^2}
\label{eq:recker}
\end{align}
with the structure factors being defined as:
\begin{align}
\hat{\rho}^{(ij)}(\ug) = e^{-\pi^2|\bkap_{\ug}|^2/(m_i\beta_0)}\,e^{(-1)^{i+1} 2\pi\ii(\ug-\uq)\cdot\uP^{(ij)}_{\zz}} \sum_{\bt}((-1)^{i+1} 2\pi\ii\bkap_{\ug})^{\bt}\,\hat A^{(ij)}_{\bt}((-1)^i\ug),
\label{eq:sf}
\end{align}
with the $\hat A$ of Eq.~\eqref{eq:fold} taken modulo $l_i$.
	By the periodic Gaussian product theorem (Proposition~\ref{prop:pgpt}), the image centroids $\uP^{(ij)}_{\uh}=\uP^{(ij)}_{\zz}+\frac{s_i}{l_i}\uh$ lie (modulo an integer) on the refined lattice $\uP^{(ij)}_{\zz} + \Zm {l_i}$, and only $l_i^3$ of them, labelled by $\uy=s_i\uh\bmod l_i$, are distinct: the sum over images is carried out once, in the fold~\eqref{eq:fold}, and every reciprocal lattice vector then costs a look-up of $\hat A^{(ij)}_{\bt}(-\ug\bmod l_i)$ instead of a sum over images (compare with Eq.~\eqref{eq:recSpace} below).
	At variance with the full convolution, a unit cell volume dependence is now present and its impact on algorithm performance will be assessed in sec.~\ref{sec:ResDisc}.

\subsection{Image structure factors and the direct-reciprocal space split}
\label{sec:isf}
	The introduction of the Ewald split for the Coulomb kernel calls for the definition of criteria that send each electron pair to be evaluated in direct or reciprocal space: these rules will be applied in sec.~\ref{sec:ResDisc} to the structure factor formulations either on the electronic superlattice if basis exponents are commensurate (as in the previous section), or in the conventional reciprocal space for generic basis sets, as reported here.
	The crux for all-electron electronic structure calculations is the presence of different lengthscales for a given electron pair density with tight exponents required by core states and diffuse basis set functions needed for reducing the basis set superposition error.

	Here, an electron pair is treated as diffuse if the combined exponent $\beta_{ij}=\beta_i+\beta_j\le\beta_{\rm dif}$ and compact otherwise.
	All the calculations of sec.~\ref{sec:ResDisc} that classify the pairs, the SCF included, use $\beta_{\rm dif}=10$\,bohr$^{-2}$.
	A quadruple can be evaluated cheaply in reciprocal space as soon as one of its pairs is diffuse.
	Conversely, the evaluation in real space is convenient only if both pairs are compact, which leads to the issue of how to efficiently represent the product of localised and diffuse functions that would be regarded as a compact pair following the combined exponent classification, yet it produces a sizable number of images.

	To efficiently deal with such ``mixed'' pairs, Claude (Anthropic) has suggested a strategy that resembles the multipolar scheme of CRYSTAL~\cite{Saunders1992}, where the density-matrix-weighted shell partitions are replaced by point multipoles outside a region defined by the shell's most diffuse exponent, and the integrals inside that region are computed exactly.
	Here an electron pair at a given $k$-point is collapsed, before contraction with the density matrix, with the diffuse function undergoing an  Hermite expansion around the centre of the narrow Gaussian, so that its image sum reduces to a single pseudo-image instead of comprising of point multipoles; these correspond to the limit of an infinite exponent for the Hermite Gaussians~\cite{Saunders1992}.
	The collapsed density is exact to a controlled Taylor order at all distances, so it serves Coulomb and exchange integrals alike and leaves no penetration region to be treated by image sums.

	A quadruple with at least one diffuse pair is evaluated solely in reciprocal space, by setting $u_0=\sqrt\rho$ in Eq.~\eqref{eq:ewald_q}, and with the wavevector summation truncated at $\kappa_{\max}$ where $e^{-\pi^2\kappa^2/\rho}$ falls below the tolerance.
	Its cost is proportional to $V\rho^{3/2}$, with $\rho = \frac{\beta_{13} \beta_{24}}{\beta_{13} + \beta_{24}} \le \beta_{\rm dif}$.
	Quadruples of two compact pairs, collapsed pairs included, are evaluated with the pair-image form~\eqref{eq:pairimg} (Eq.~\eqref{eq:eriPI} for $\bl\neq\bzero$) and the kernel~\eqref{eq:ewald_q} split at the fixed value $u_0=u_c=1$\,bohr$^{-1}$.
	This either-diffuse rule is that of the ERI route timed in sec.~\ref{sec:ResDisc}; the SCF of sec.~\ref{sec:impl_hf} removes the short-range part only from quadruples of two diffuse pairs, and splits all the others at the global $\omega$ (App.~\ref{app:eri}).
	The pair structure factors for the pairs $(1,3)$ and $(2,4)$ are given by:
\begin{align}
\hat\rho^{(ij)}(\ug)&=e^{-\pi^2|\bkap_{\ug}|^2/\beta_{ij}}\sum_{\uh}e^{2\pi\ii\uh\cdot\uk_j}\,e^{-\mu_{ij}|\bR^{(ij)}_{\uh}|^2}\,e^{(-1)^{i+1} 2 \pi \ii (\ug-\uq)\cdot\uP^{(ij)}_{\uh}}
\sum_{\bt} \big((-1)^{i+1} 2\pi\ii\bkap_{\ug}\big)^{\bt} \, \hat E^{\bl_i\bl_j}_{\bt}(\bR^{(ij)}_{\uh}),
\label{eq:isf}
\end{align}
	with the usual reduced exponents  $\mu_{ij}=\beta_i\beta_j/\beta_{ij}$, and the remaining quantities defined as in sec.~\ref{sec:pif} and App.~\ref{app:herm}.
	The ERIs are evaluated in reciprocal space as the truncated wavevector summation, completely analogous to the structure factor form of the superlattice route:
	\begin{align}
	\langle1\,2|3\,4\rangle&=\Big(\frac{\pi^2}{\beta_{13}\beta_{24}}\Big)^{3/2}\frac{1}{\pi V}\sum_{\ug\neq\uq}\frac{\hat\rho^{(13)}(\ug)\,\hat\rho^{(24)}(\ug)}{|\bkap_{\ug}|^2}.
	\label{eq:recSpace}
	\end{align}
The only difference between the two routes resides in how the structure factors are evaluated, and this represents a bench test case for assessing the computational viability of the superlattice route as an alternative to established computational strategies.

\section{Results and Discussion} \label{sec:ResDisc}

\subsection{Computational details.} \label{sec:CompDtls}
	The test systems considered in this study are C (diamond) and hexagonal BN.
	This is a minimal test case that should however be able to highlight the points of strength of the method proposed.
	A more diverse set of materials is going to be considered in a future study, concurrently with the implementation of basis set optimisation algorithms, compatible with commensurate basis sets, required by the superlattice route.
	All calculations performed in this study employ the 6-31G* basis set with Cartesian $d$ functions and its published contraction coefficients, in which every primitive with $\beta\le3$\,bohr$^{-2}$ is replaced by an integer multiple of a common unit, $\beta=n\, \beta_0 $; primitives with $\beta>3$\,bohr$^{-2}$ (core and tight valence) are left unchanged.
	A total of 36 commensurate Cartesian primitives per cell for diamond and 37 for h-BN have been used.
	The test cases (the diffuse block of h-BN and the full basis of diamond), the thresholds and the Ewald-split parameters of the three routes are detailed in the Supporting Information.
	Against the parent 6-31G* basis set, the snapped sets raise the HF energy by 0.60\,m$E_h$ per atom for diamond ($k$ meshes $3\times 3 \times 3$ and $5 \times 5 \times 5$) and by 0.04-0.06\,m$E_h$ per atom for bulk h-BN ($2\times2\times1$ and $3\times3\times1$), in comparison with PySCF\cite{PySCF2020, PySCF2026} single points energy calculations.
	Given that the aim of this study is to characterise the method for the efficient calculation of the ERIs, these little discrepancies for the energies are deemed inconsequential.
	In secs.~\ref{sec:resC}-\ref{sec:resA}  the reference tensors are computed with the image structure-factor route at $\mathsf{btol}=10^{-13}$, and in Figs.~\ref{fig:B} and~\ref{fig:A} every route runs at the loosest threshold whose largest relative error with respect to the reference is below $10^{-10}$.
	All calculations were performed on an AMD Ryzen 9 5900X processor and the timings refer to single-thread runs.
	The algorithm has been coded in Matlab \cite{Matlab2026}.

\subsection{Accuracy and cost of the three routes}\label{sec:resC}
\begin{figure}
 \includegraphics[width=14cm]{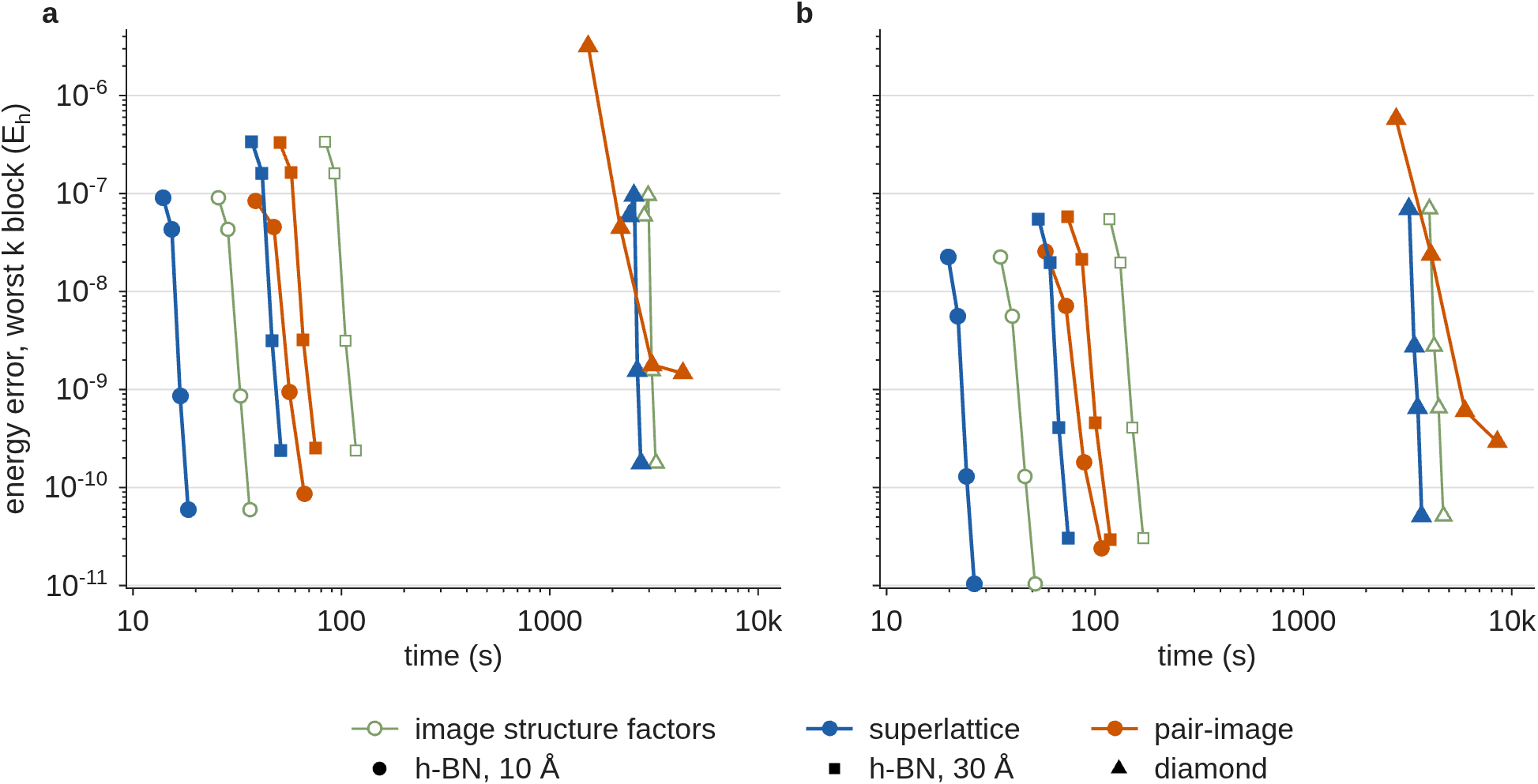}%
 \caption{Worst-block energy error $\Delta E^{X}$ of Eq.~\eqref{eq:dE} against the one-thread time of the integral run, for the direct (a) and exchange (b) energies, at $\mathsf{btol}=10^{-8},\dots,10^{-11}$ (from top to bottom along each curve). 
 	The reference tensor is computed at $\mathsf{btol}=10^{-13}$; the density is the converged HF density in the main text. 
 \label{fig:C}}
 \end{figure}

	The energy errors of Fig.~\ref{fig:C} are evaluated at converged closed-shell HF densities, computed with the same Riemann-Bloch basis (the full snapped 6-31G* set) on $\Gamma$-centred meshes that contain the bench $\uk$-points $\Gamma$ and M for h-BN and $\Gamma$ and L for diamond ($2\times2\times1$ for h-BN, $2^3$ for diamond), with integral screening threshold $\mathsf{btol}=10^{-8}$ and convergence parameters for the HF calculations set to $\mathsf{etol}=10^{-7}\,E_h$  and $\mathsf{dtol} = 10^{-5}$ in the largest element of the commutator $\mathbf{FDS}- \mathbf{SDF}$.
	The SCF builds its Coulomb and exchange operators from the same pair images with an Ewald split; it does not use the superlattice route, so the densities do not depend on the route under test.
	The SCF total energies agree with PySCF
	to 3.6, 10 and 2.8\,$\mu E_h$ per cell for h-BN 10\,\AA , h-BN 30\,\AA\ and diamond.


	With the density matrix $D(\mathbf k)=2\,C_{\rm occ}(\mathbf k)C_{\rm occ}(\mathbf k)^\dagger$ in the primitive basis,
the Coulomb and exchange energies are computed as:
\begin{equation}
E^{J}_{ij}=\tfrac12\sum_{abcd}D_{ca}(\mathbf k_i)\,D_{db}(\mathbf k_j)\,V^{J}_{ij}(ac,bd),\qquad
E^{K}_{ij}=-\tfrac14\sum_{abcd}D_{da}(\mathbf k_i)\,D_{cb}(\mathbf k_j)\,V^{K}_{ij}(ac,bd),
\label{eq:Eblock}
\end{equation}
so that on a mesh of $N_k$ points the two-electron energy per cell is $E_2=N_k^{-2}\sum_{ij}\big(E^{J}_{ij}+E^{K}_{ij}\big)$.
Fig.~\ref{fig:C} shows, for each route (pair-image, image structure factors, superlattice) and each truncation threshold $\mathsf{btol}=10^{-8}-10^{-11}$, the error in the direct and exchange energies for the worst performing $\uk$-point pair blocks, evaluated at the fixed electron density specified above:
\begin{equation}
\Delta E^{X}(\mathrm{tol})=\max_{ij}\big|E^{X}_{ij}[V_{\rm tol}]-E^{X}_{ij}[V_{\rm ref}]\big|,\qquad X=J,K,
\label{eq:dE}
\end{equation}
with $V_{\rm ref}$ the image structure-factor tensor at $\mathsf{btol}=10^{-13}$.
	$\Delta E$ is therefore the first-order energy error caused by the integral truncation alone. 

	All three routes converge as the threshold is tightened: the worst-block error goes from between $2\times10^{-8}$ and $3\times10^{-6}\,E_h$ at $\mathsf{btol}=10^{-8}$ to between $10^{-11}$ and $2\times10^{-9}\,E_h$ at $10^{-11}$, the upper end being the Hartree error of the pair-image route on diamond, discussed below.
	The image structure-factor and superlattice routes give the same tensor (their errors coincide to $4\times10^{-12}\,E_h$), so in Fig.~\ref{fig:C} the two curves of each system are displaced horizontally only: at equal error the superlattice route is faster by a factor of 1.8-2.0 for h-BN with 10\,\AA\ of vacuum, 2.2-2.3 with 30\,\AA, and practically on a par (1.17-1.27) for diamond.
	With respect to the pair-image route the gain of the superlattice route is 2.8-4.1 (h-BN, 10\,\AA) which narrows down to  1.4-1.6 for h-BN with 30\,\AA\ vacuum.
	For diamond the comparison depends on the accuracy required: at $\mathsf{btol}=10^{-8}$ the pair-image route is faster, but its Hartree error is 
	larger ($3.2\times10^{-6}$ against $5.9\times10^{-8}\,E_h$); at $10^{-9}$ it is both faster and more accurate for the Coulomb energy. 
	At tighter tolerances, from $10^{-10}$ on, the superlattice route is faster at a lower error, whereas the Coulomb error of the pair-image route levels off.

\subsection{Dependence on the vacuum size}\label{sec:resB}
\begin{figure}
 \includegraphics[width=14cm]{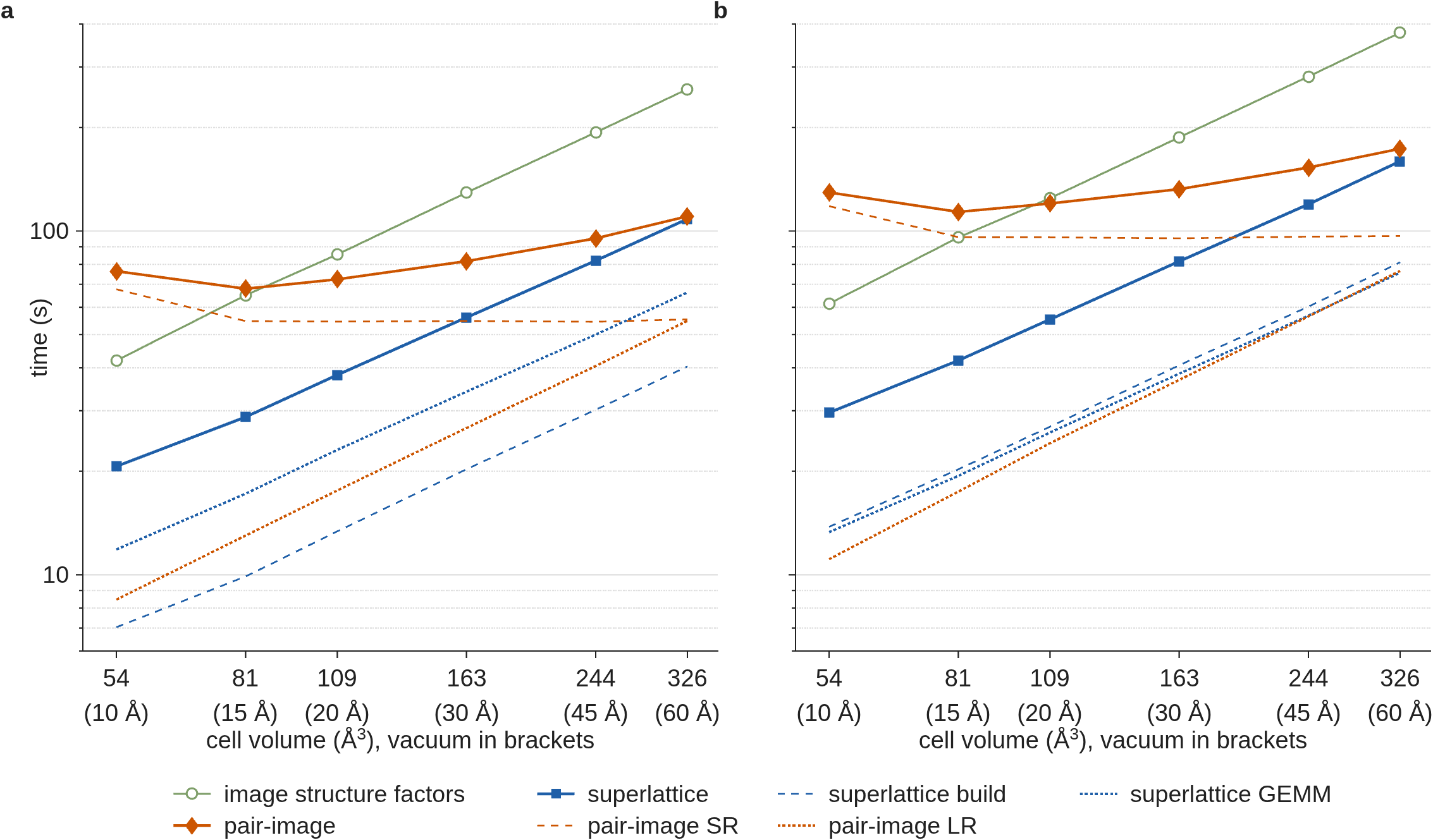}%
 \caption{Compute time against cell volume for hexagonal BN slabs (vacuum size reported in bracket): ERI construction for the diffuse block of the monolayer. 
 	On the left timing for the direct Hartree contribution is shown and on the right panel same quantity for the Fock exchange term. 
 	The pair-image route (orange, solid line) is shown with its short-range (orange, dashed line) and long-range (orange, dotted line) parts, together with the image structure-factors (green line) and the superlattice route (blue, solid line) with the build of the folded structure factors (blue, dashed line) and their contraction (blue, dotted line).
 \label{fig:B}}
 \end{figure}

	Application of electronic structure methods to systems of technological relevance often requires padding the simulation cell with a vacuum in order to minimise the interaction between replicas of the system.
	Also in this case, implementations in direct and reciprocal space sit at opposite ends of the spectrum, with either the Ewald split decomposition or the image structure factors implementation being more efficient for different vacuum paddings. 
	Fig.~\ref{fig:B} shows the one-thread compute time to build the Hartree and exchange tensors of the diffuse block of h-BN as a function of the cell volume, from 10 to 60\,\AA\ of vacuum, at $\mathsf{btol}=10^{-12}$.
	Both reciprocal-space routes grow linearly with the volume, as the number of reciprocal lattice vectors within the cutoff does, but with different slopes: a linear fit between 15 and 60\,\AA\ gives 0.118 (direct) and 0.171 (exchange)\,s\,bohr$^{-3}$ for the image structure factors and 0.048 and 0.071\,s\,bohr$^{-3}$ for the superlattice route, which is therefore 2.0--2.4 times faster over the whole ladder. 
	The difference is the cost of the structure factors: the image route sums over the images of every pair at each reciprocal lattice vector, whereas the superlattice route sums over them once, in the fold, and then looks up one of $l_i^3$ values per vector; both the build of the folded structure factors and their contraction (GEMM, dashed and dotted blue lines) grow linearly with $V$.

	The pair-image route, on the other hand, shows a non-monotone behaviour, owing to the short- and long-range contributions in the Coulomb kernel.
	Its real-space part stops growing beyond 15\,\AA, once the vacuum exceeds the range of the short-range kernel, and its cost then grows only through the long-range Ewald sum, whose slope 
	is about half that of the superlattice route.
	For the range of vacuum paddings considered, the superlattice route still outperforms the conventional pair image route and only for a vacuum thickness of more than 60~\AA\  the pair-image route is expected to be the fastest for this diffuse block of basis functions.

	The structure-factor form of the superlattice route keeps the volume dependence of reciprocal-space methods. 
	A cost independent of the cell volume requires the modular convolution form, which is expected to be competitive for bases with small convolution lengths $L$, 
	or by approximating the four-centre ERIs with three-centre counterparts in a resolution of the identity-type implementation.
	
\subsection{Timing per angular momentum classes}\label{sec:resA}
\begin{figure}
 \includegraphics[width=17cm]{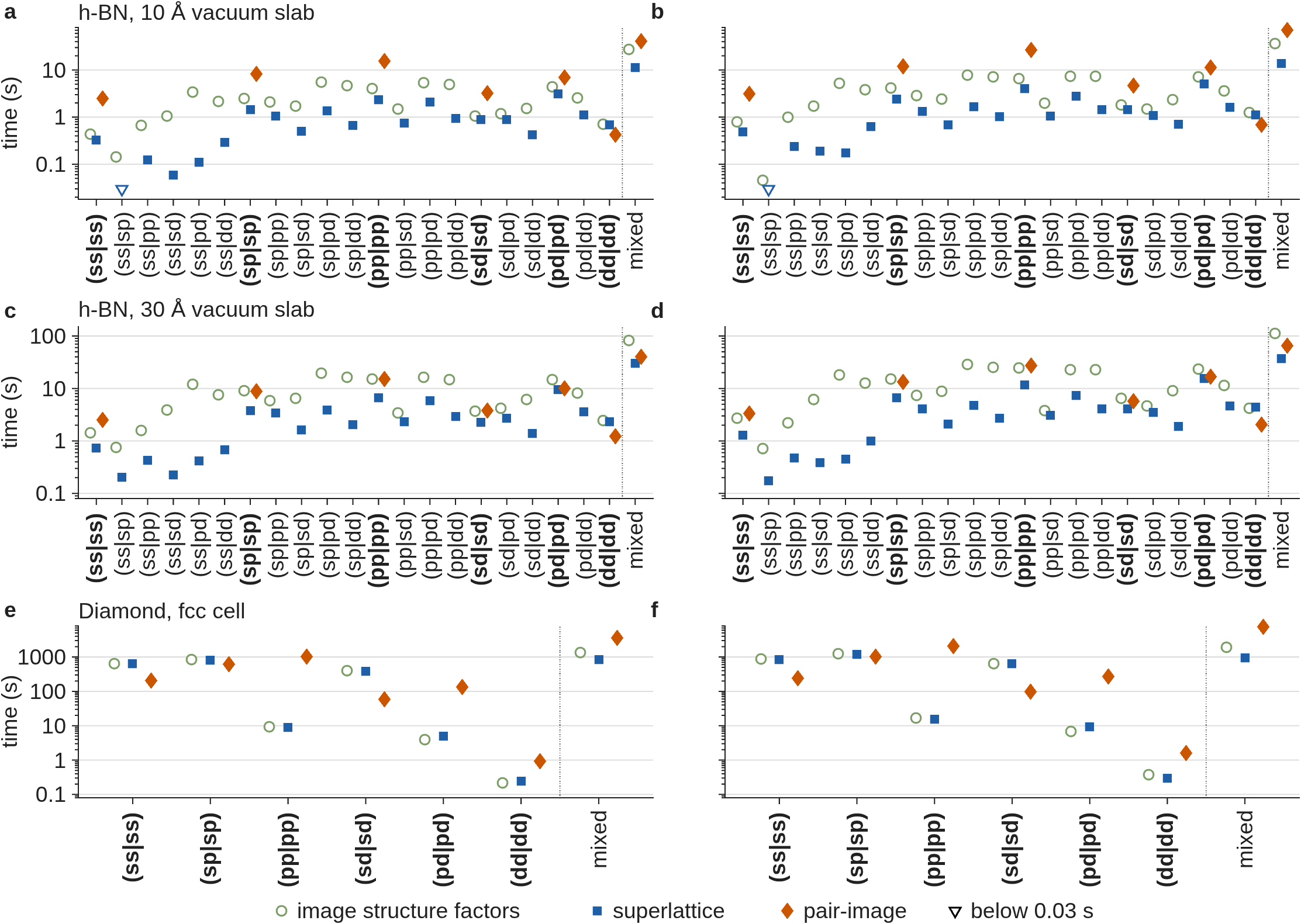}%
 \caption{Compute time for the calculation of direct Hartree (left column) and Fock exchange (right column) per angular momentum class of the quadruple.
 The systems considered are  hexagonal BN slab with a 10 \AA\ vacuum (top row) and with a 30 \AA\ vacuum (middle row), bottom row shows the diagonal and cumulative mixed classes for diamond.
 Each route runs at the loosest threshold that meets a relative tensor error of $10^{-10}$ (pair-image $10^{-12}$; image structure factors and superlattice $10^{-12}$ for h-BN and $10^{-11}$ for diamond).
 Diagonal classes (in boldface on the horizontal axis) are timed as separate runs; for h-BN the mixed classes of the image structure-factor and superlattice routes are obtained by subtraction, and the last point of each row (“mixed”) is the full run minus the sum of the diagonal classes. 
 	Because the routes share work between classes (structure-factor builds, kernel tables, pair set-up), the class times do not add up exactly to the full run.
	For the image structure-factor route on h-BN the mixed classes obtained by subtraction add up to 1.4--1.7 times the ``mixed'' point;
	 for the superlattice route the two agree within 4\,\%.
 \label{fig:A}}
 \end{figure}

	The total runtimes for the evaluation of the ERIs in diamond and h-BN (10 \AA\ and 30 \AA\ vacuum slab) are reported in Tab.\ref{tab:speedup}.
	The superlattice route appears to be faster than the competing conventional algorithms, with a margin that is expected to increase, especially for the case of diamond, where the presence of core states with non-commensurate exponents might have narrowed the advantage over the image structure factor method.
	This is backed by the data in Fig.~\ref{fig:A} where the compute times for each angular momentum class of the quadruple entering the ERI are reported.
	Starting with the case of diamond (bottom row in figure) one can see that the pair-image implementation is at its fastest for quadruples containing not snapped core states, where image structure factors and superlattice routes are on a tie.
	The two structure factor routes consistently beat the pair image summation when diffuse states are considered, and the superlattice route improves on the image structure factors for mixed quadruples.
	For the case of h-BN the superlattice route is more  performant than the alternatives for almost all angular momentum classes present.
	The class decomposition thus suggests a dispatch of each class to the route that serves it best, which is left for future development of the RBS formalism within the software $\mathtt{BandITS}$ of forthcoming release.
		
	\begin{table}
 \centering
 \caption{Total one-thread times (s) of the full direct (J) and exchange-type (K) ERIs of Fig.~\ref{fig:A}, and speed-up of the superlattice route (SL) with respect to the pair-image (PI) and image structure-factor (ISF) routes, $t_{\rm PI}/t_{\rm SL}$ and $t_{\rm ISF}/t_{\rm SL}$. Thresholds as in Fig.~\ref{fig:A}.}
 \label{tab:speedup}
 \begin{tabular}{@{}llrrrcc@{}}
 \toprule
 & & \multicolumn{3}{c}{time (s)} & \multicolumn{2}{c}{speed-up of SL} \\
 \cmidrule(lr){3-5}\cmidrule(l){6-7}
 system & tensor & PI & ISF & SL & PI/SL & ISF/SL \\
 \midrule
 h-BN, 10\,\AA\ & J & 77.5 & 40.6 & 20.0 & 3.87 & 2.03 \\
               & K & 129.4 & 58.6 & 28.4 & 4.55 & 2.06 \\[2pt]
 h-BN, 30\,\AA\ & J & 81.6 & 128.2 & 55.5 & 1.47 & 2.31 \\
               & K & 134.1 & 187.0 & 81.1 & 1.65 & 2.31 \\[2pt]
 diamond       & J & 5627 & 3256 & 2713 & 2.07 & 1.20 \\
               & K & 11365 & 4693 & 3689 & 3.08 & 1.27 \\
 \bottomrule
 \end{tabular}
\end{table}

\section{Conclusions}\label{sec:cncl}
	In this study I have presented the analytical evaluation of ERIs entering the HF method using RBSs.
	The suggestion of RBSs as a basis set for electronic structure calculations goes back to ref.\citenum{Zeiner1998} but it has gone unheeded to-date, possibly owing to the commonality with periodised Gaussians.
	Yet, it has been shown here that the formalism of automorphic forms, with their modularity constraints, can be successfully exploited in designing the next generation of electronic structure algorithms.
	In this study the use of artificial intelligence has been put to fruition for the development of a (hopefully) more robust machine-generated implementation, in comparison with human-written codes.

	As mentioned before, the use of the superlattice route impinges on the use of non-commensurate basis sets.
	The development of basis-set optimisation routines compatible with the commensurate requirement is the topic of ongoing  research and it is planned for future public release within the code $\mathtt{BandITS}$.

\section*{Acknowledgments}
The use of Claude (Anthropic) is very kindly acknowledged.

\appendix
\section{Proofs of some Equations in the main text} \label{app:proofs}
\subsection{Proof by induction of the recursion formula for RBSs with $\bl\neq\bzero$}
\label{app:induction}
Define the function $\varphi^{(\bl)}_{\uk}(\uc|\beta) = \phi^{(\bl)}_{\uk}(\uc|\zz, \beta)$; by Eq.~\eqref{eq:rbs} the RBS depends on $\uc$ and $\uw$ only through $\uc-\uw$, so that translational invariance means $\phi^{(\bl)}_{\uk}(\uc| \uw, \beta) = \varphi^{(\bl)}_{\uk}(\uc - \uw| \beta)$, with $\beta$ defining the electronic lattice through the period matrix $\OO=\ii\beta\GG/\pi$ as in Eq.~\eqref{eq:rbs-theta}.
The shifted function $\varphi^{(\bl)}$ satisfies the requirement:
\begin{align}
\left( \frac{\partial}{\partial \xi_j} + \frac{\partial}{\partial w_j} \right) \varphi^{(\bl)}_{\uk}(\uc - \uw|\beta) = 0
\label{eq:derInv}
\end{align}
since it depends on an antisymmetric combination of the variables with respect to which the derivative is computed.
The function of angular momentum $\bl+\bm e_i$ is formed with the ladder operator of sec.~\ref{sec:gen}:
\begin{align}
\varphi^{(\bl+\bm e_i)}_{\uk}(\uc - \uw|\beta) = \big(\TT(\uc - \uw)\big)_i\, \varphi^{(\bl)}_{\uk}(\uc - \uw|\beta) - \frac{1}{2 \pi\ii} \D_i\varphi^{(\bl)}_{\uk}(\uc - \uw|\beta).
\end{align}
The function $\varphi^{(\bl+\bm e_i)}_{\uk}(\uc - \uw|\beta)$ thus formed satisfies requirement~\eqref{eq:derInv}, and it is therefore a Bloch state since the $\varphi^{(\bl)}_{\uk}$ also are.

In ref.~\citenum{Maggio2025} the recursion is written with the position $\uc$ alone, the derivative acting on the modular component $\ratthe{\uw}{\zz}$ of Eq.~\eqref{eq:rbs-theta} only.
Let
\begin{align}
\tilde\D_i=e^{-2\pi\ii\uw\cdot\uk}\,\D_i\,e^{2\pi\ii\uw\cdot\uk}=\D_i+2\pi\ii\,(\TT\uw)_i
\end{align}
denote that derivative, i.e.\ $\D_i$ with the Bloch phase $e^{-2\pi\ii\uw\cdot\uk}$ of Eq.~\eqref{eq:rbs-theta} held fixed.
	One wants to show that $\phi^{(\bl+\bm e_i)}_{\uk}$ constructed in this way is a Bloch state if $\phi^{(\bl)}_{\uk}$ also is.
Proceed by induction as follows: from the lowest order direct calculations one has:
\begin{align}
\label{eq:A1}
& \phi^{(\bzero)}_{\uk}(\uc| \uw, \beta) = \varphi^{(\bzero)}_{\uk}(\uc - \uw| \beta) \\
\label{eq:A2}
& \tilde\D_i\, \phi^{(\bzero)}_{\uk}(\uc| \uw, \beta)  = 2 \pi\ii\, (\TT\uw)_i\, \varphi^{(\bzero)}_{\uk}(\uc - \uw| \beta) + \D_i \varphi^{(\bzero)}_{\uk}(\uc - \uw| \beta)
\end{align}
then, by induction hypothesis one assumes that properties~\eqref{eq:A1}--\eqref{eq:A2} hold for $\bl$, to then construct $\phi^{(\bl+\bm e_i)}_{\uk}$ thanks to the recursion formula:
\begin{align}
\phi^{(\bl+\bm e_i)}_{\uk}(\uc | \uw,\beta) = (\TT\uc)_i\, \phi^{(\bl)}_{\uk}(\uc | \uw, \beta) - \frac{1}{2 \pi\ii} \tilde\D_i\phi^{(\bl)}_{\uk}(\uc | \uw, \beta).
\end{align}
It is not obvious if the $\phi^{(\bl+\bm e_i)}_{\uk}$ so constructed fulfils~\eqref{eq:derInv}: then one employs the induction hypothesis to show that $\phi^{(\bl+\bm e_i)}_{\uk}(\uc|\uw,\beta) = \varphi^{(\bl+\bm e_i)}_{\uk}(\uc-\uw|\beta)$; since $\varphi^{(\bl+\bm e_i)}_{\uk}$ manifestly satisfies property~\eqref{eq:derInv}, it follows that so does $\phi^{(\bl+\bm e_i)}_{\uk}$ and therefore the Bloch states constructed with the aid of the recursion formula are manifestly invariant with respect to the unit cell origin choice.

Introduce the notation:
\begin{align}
E_{\uk}(\uc|\uw) = e^{\ii \pi \uc \cdot \OO \uc} \, e^{-2 \pi\ii  \uw \cdot \uk} \, e^{\ii \pi \uw \cdot \OO \uw} \, e^{2 \pi\ii \uw \cdot (\uk -\OO \uc)}
\end{align}
which allows to write the Bloch state for $\bl=\bzero$ as:
\begin{align}
\phi^{(\bzero)}_{\uk}(\uc| \uw , \beta) = E_{\uk}(\uc| \uw) \, \vartheta(\uk - \OO \uc + \OO \uw |\OO)
\end{align}
now take the derivative $\tilde\D_i$ of $\phi^{(\bzero)}_{\uk}$ with respect to $\uz = \uk - \OO \uc$ (at fixed $\uc$, $\partial/\partial\uz=\partial/\partial\uk$), the Bloch phase $e^{-2 \pi\ii  \uw \cdot \uk}$ in $E_{\uk}$ being held fixed, so that only the factor $e^{2\pi\ii\uw\cdot\uz}$ of $E$ is differentiated:
\begin{align}
\tilde\D_i \phi^{(\bzero)}_{\uk}(\uc| \uw, \beta) &=  \D_i\left[ E(\uz) \right]\vartheta(\uz + \OO \uw |\OO) + E(\uz)\, \D_i\left[ \vartheta(\uz + \OO \uw |\OO)\right] \nonumber \\
& = 2\pi\ii\, (\TT\uw)_i\, E(\uz)\, \vartheta(\uz + \OO \uw |\OO) + E(\uz)\, \D_i\left[ \vartheta(\uz + \OO \uw |\OO)\right] \nonumber \\
& = 2\pi\ii\, (\TT\uw)_i\, \phi^{(\bzero)}_{\uk}(\uc | \uw, \beta) +E_{\uk}(\uc |\uw)\, \D_i\left[ \vartheta(\uk - \OO \uc + \OO \uw |\OO)\right] \nonumber \\
& = 2\pi\ii\, (\TT\uw)_i\, \varphi^{(\bzero)}_{\uk}(\uc - \uw | \beta) + E_{\zz}(\uc -\uw |\zz)\, \D_i\left[ \vartheta\big(\uk - \OO (\uc - \uw) \big|\OO\big)\right] \nonumber \\
& = 2\pi\ii\, (\TT\uw)_i\, \varphi^{(\bzero)}_{\uk}(\uc - \uw | \beta) + \D_i \varphi^{(\bzero)}_{\uk}(\uc - \uw | \beta)
\end{align}
therefore
\begin{align}
\phi^{(\bm e_i)}_{\uk}(\uc | \uw, \beta) &=
(\TT\uc)_i\, \varphi^{(\bzero)}_{\uk}(\uc - \uw | \beta)
- (\TT\uw)_i\, \varphi^{(\bzero)}_{\uk}(\uc - \uw | \beta)
- \frac{1}{2\pi\ii} \D_i \varphi^{(\bzero)}_{\uk}(\uc - \uw | \beta) \nonumber \\
& = \big(\TT(\uc  - \uw)\big)_i\, \varphi^{(\bzero)}_{\uk}(\uc - \uw | \beta)
- \frac{1}{2\pi\ii} \D_i \varphi^{(\bzero)}_{\uk}(\uc - \uw | \beta)
= \varphi^{(\bm e_i)}_{\uk}(\uc - \uw | \beta)
\end{align}
The recursion expression for a Bloch state then is:
\begin{align}
\phi^{(\bl+\bm e_i)}_{\uk}(\uc | \uw, \beta) = (\TT\uc)_i\, \phi^{(\bl)}_{\uk}(\uc | \uw, \beta) - \frac{1}{2 \pi\ii} \tilde\D_i\phi^{(\bl)}_{\uk}(\uc | \uw, \beta),
\end{align}
which, since $\tilde\D_i=\D_i+2\pi\ii(\TT\uw)_i$, is the ladder operator $\hat R_i$ of sec.~\ref{sec:gen}.

\subsection{Proof of Eq.~\eqref{eq:mumford}}
Write $\ux_1=\uj_1+\ua/n_1$, $\ux_2=\uj_2+\ub/n_2$ with $\uj_1,\uj_2\in\Z^g$; the left-hand side is
$\sum_{\uj_1,\uj_2}\exp\{\ii\pi(n_1\ux_1\cdot\OO\ux_1+n_2\ux_2\cdot\OO\ux_2)+2\pi\ii(\ux_1\cdot\uz_1+\ux_2\cdot\uz_2)\}$. With
$\underline X=(n_1\ux_1+n_2\ux_2)/n$ and $\underline Y=(\ux_1-\ux_2)/n$ one has
$n_1\ux_1\cdot\OO\ux_1+n_2\ux_2\cdot\OO\ux_2=n\,\underline X\cdot\OO\underline X+n_1n_2n\,\underline Y\cdot\OO\underline Y$ and
$\ux_1\cdot\uz_1+\ux_2\cdot\uz_2=\underline X\cdot(\uz_1+\uz_2)+\underline Y\cdot(n_2\uz_1-n_1\uz_2)$. Put
$\uj_1-\uj_2=\unu+n\underline r$, $\unu\in(\Z/n\Z)^g$: then
$\underline X=\uj_2+n_1\underline r+(n_1\unu+\ua+\ub)/n$ and $\underline Y=\underline r+(n_1n_2\unu+n_2\ua-n_1\ub)/(n_1n_2n)$. For fixed
$\unu$ the map $(\uj_2,\underline r)\mapsto(\uj_2+n_1\underline r,\underline r)$ is a bijection of $\Z^{2g}$, so the double sum factorises
into the two $\vartheta$-functions of~\eqref{eq:mumford}.

\subsection{Proof of Eqs.~\eqref{eq:Cnu-sum}-\eqref{eq:Cnu}}
Insert~\eqref{eq:rbs} for both factors (the conjugate carries $e^{-2\pi\ii\un\cdot\uk_1}$) and apply the Gaussian product theorem to
each pair of terms $(\un,\un')$,
\[
e^{-\beta_1|\TT(\uc-\un-\uw_1)|^2}e^{-\beta_3|\TT(\uc-\un'-\uw_3)|^2}=e^{-\mu|\TT(\un'+\uw_3-\un-\uw_1)|^2}e^{-\beta_{13}|\TT(\uc-\uP)|^2},
\]
with $\uP=[n_1(\un+\uw_1)+n_3(\un'+\uw_3)]/m$. Write $\un'=\un+\uh$ and $\uh=\unu+m\uj$, $\unu\in\Zm m$, $\uj\in\Z^3$. Then
$\uP=\un+n_3\uj+\ual_{\unu}$ and the phase is $e^{2\pi\ii\un\cdot\uq}e^{2\pi\ii\uh\cdot\uk_3}$. The shift $\un\to\un-n_3\uj$ turns the
$\un$-sum into $e^{-2\pi\ii n_3\uj\cdot\uq}\phi^{(\bzero)}_{\uq}(\uc|\ual_{\unu},\beta_{13})$, which gives~\eqref{eq:Cnu-sum}. For~\eqref{eq:Cnu},
write $\unu+m\uj+\Delta\uw=m(\uj+\ua)$ with $\ua=(\unu+\Delta\uw)/m$: the Gaussian becomes $e^{\ii\pi(\uj+\ua)\cdot n_1n_3m\OOz(\uj+\ua)}$
and the phases combine into $e^{2\pi\ii(\uj+\ua)\cdot(m\uk_3-n_3\uq)}$ times the prefactors shown, with $m\uk_3-n_3\uq=n_1\uk_3+n_3\uk_1$.

\section{Matrix elements for higher angular momentum}\label{app:highl}
For $\bl_1,\bl_2\neq\bzero$ all matrix elements follow from the Hermite (McMurchie--Davidson) expansion of the product of two
Cartesian Gaussians~\cite{McMurchie1978}. Its coefficients depend on the image index $\uh$ only through the relative vector
$\bR_{\uh}$; this single fact carries over to any $\bl$ both the $\vartheta$-derivative form of the overlap and kinetic terms (Lemma~\ref{lem:theta}) and the coset fold of a commensurate pair (Prop.~\ref{prop:pgpt}).
The notation is that of
sec.~\ref{sec:oneel}: bra $1$ centred at $\TT\uw_1$, ket $2$ at $\TT(\uw_2+\uh)$, $\beta_{12}=\beta_1+\beta_2$, $\mu_{12}=\mu=\beta_1\beta_2/\beta_{12}$,
$\bR_{\uh}=\TT(\uw_1-\uw_2-\uh)$, $\uP_{\uh}=(\beta_1\uw_1+\beta_2(\uw_2+\uh))/\beta_{12}$; Hermite indices $\bt$ are Cartesian multi-indices,
$|\bt|=t_1+t_2+t_3$, $\bt\le\bl$ componentwise, and $(\bm v)^{\bt}=\prod_iv_i^{t_i}$. Primitives are unnormalised.

\begin{lemma}[Lattice sums as $\vartheta$-derivatives]\label{lem:theta}
For any polynomial $F$,
\begin{equation}
\sum_{\uh}e^{2\pi\ii \uh\cdot\uk}F(\bR_{\uh})e^{-\mu|\bR_{\uh}|^2}
=e^{-2\pi\ii (\uw_2-\uw_1)\cdot\uk}\,F\!\Big(-\frac{1}{2\pi\ii }\D\Big)\,
\ratthe{\uw_2-\uw_1}{\zz}(\uk|\OO_\mu),
\label{eq:master}
\end{equation}
with $\OO_\mu=\frac{\ii \mu}{\pi}\GG$, and $\D_i=\sum_jT_{ij}\frac{\partial}{\partial k_j},$ the derivatives acting on $\vartheta$ only.
\end{lemma}
\begin{proof}
With $\Delta\uw=\uw_2-\uw_1$: $\ratthe{\Delta\uw}{\zz}(\uk|\OO_\mu)=\sum_{\uh}
e^{-\mu|\TT (\uh+\Delta\uw)|^2}e^{2\pi\ii (\uh+\Delta\uw)\cdot\uk}$. Each $\partial_{k_j}$ brings down
$2\pi\ii (\uh+\Delta\uw)_j$, so $-\D_i/(2\pi\ii )$ brings down $-(\TT (\uh+\Delta\uw))_i=(\bR_{\uh})_i$.
\end{proof}


Lemma~\ref{lem:theta} turns every lattice sum of a polynomial in $\bR_{\uh}$, weighted by the Bloch phase and by $e^{-\mu|\bR_{\uh}|^2}$,
into the same polynomial in $-\D/2\pi\ii$ acting on one $\vartheta$-function per electron pair.

\subsection{Hermite expansion}\label{app:herm}
The representation of the product of two Gaussians can be expanded in terms of the Hermite Gaussians $\Lambda_{\bt}(\bx)$ \cite{Helgaker2000}:
\begin{equation}
G^{(\bl_1,\beta_1)}(\bx-\TT\uw_1)\,G^{(\bl_2,\beta_2)}\big(\bx-\TT(\uw_2+\uh)\big)=e^{-\mu|\bR_{\uh}|^2}
\sum_{\bt\le\bl_1+\bl_2}\hat E^{\bl_1\bl_2}_{\bt}(\bR_{\uh})\,\Lambda_{\bt}(\bx-\TT\uP_{\uh}),
\label{eq:herm}
\end{equation}
with the Hermite Gaussians defined as $\Lambda_{\bt}(\bx-\bP)=\frac{\partial^{\bt}}{\partial \bP^{\bt}}\,e^{-\beta_{12}|\bx-\bP|^2}$, with the Cartesian centre $\bP=\TT\uP_{\uh}$ and expansion coefficients $\hat E^{\bl_1\bl_2}_{\bt}(\bR)=\prod_{i=1}^3\hat E^{\ell_{1,i}\ell_{2,i}}_{t_i}(R_i)$.
The one-dimensional coefficients are polynomials
of degree $i+j-t$ in the Cartesian component $X$ of $\bR$, generated from $\hat E^{00}_0=1$ (and $\hat E^{ij}_t=0$ for $t<0$ or $t>i+j$) by the McMurchie-Davidson recurrence relations\cite{Helgaker2000}
\begin{align}
\hat E^{i+1,j}_t&=\frac{1}{2\beta_{12}}\hat E^{ij}_{t-1}-\frac{\beta_2}{\beta_{12}}X\,\hat E^{ij}_t+(t+1)\hat E^{ij}_{t+1},\nonumber\\
\hat E^{i,j+1}_t&=\frac{1}{2\beta_{12}}\hat E^{ij}_{t-1}+\frac{\beta_1}{\beta_{12}}X\,\hat E^{ij}_t+(t+1)\hat E^{ij}_{t+1},
\label{eq:Erec}
\end{align}
where $-\beta_2X/\beta_{12}$ and $\beta_1X/\beta_{12}$ are the components of $\TT(\uP_{\uh}-\uw_1)$ and $\TT(\uP_{\uh}-\uw_2-\uh)$.
The Fourier transform of a single Hermite Gaussian, with sign $\sigma=\pm1$ of the exponent left unspecified, is
\begin{equation}
\int_{\R^3}d^3\bx\;e^{\sigma2\pi\ii\bkap\cdot\bx}\,\Lambda_{\bt}(\bx-\TT\uP)
=\Big(\frac{\pi}{\beta_{12}}\Big)^{3/2}e^{-\pi^2|\bkap|^2/\beta_{12}}\,e^{\sigma2\pi\ii\bkap\cdot\TT\uP}\,\big(\sigma2\pi\ii\bkap\big)^{\bt}.
\label{eq:hermFT}
\end{equation}
	At $\bkap=\bkap_{\ug}={}^t\TT^{-1}(\ug-\uq)$ the phase is $e^{\sigma2\pi\ii(\ug-\uq)\cdot\uP}$.
	Applying Eq.~\eqref{eq:hermFT} to every image of Eq.~\eqref{eq:herm}, with its Bloch phase $e^{2\pi\ii\uh\cdot\uk_2}$, summing over $\uh$ and taking out the factor $(\pi/\beta_{12})^{3/2}$ gives, with $\sigma=(-1)^{i+1}$ for the pair $(i,j)$, the image structure factors of Eq.~\eqref{eq:isf}, which carry the ERIs in reciprocal space as reported in App.~\ref{app:eri}.

\subsection{Overlap and kinetic energy}\label{app:one}

Factorising the Cartesian components ($e^{-\beta_{12}|\bm y|^2}$ is isotropic in Cartesian coordinates),
since $\int_{\R^3}\Lambda_{\bt}=\delta_{\bt,\bzero}(\pi/\beta_{12})^{3/2}$, the one-dimensional overlap is
$s_{ij}(X)=(\pi/\beta_{12})^{1/2}\hat E^{ij}_0(X)$, which reads explicitly as:
\begin{equation}
s_{ij}(X)=\sum_{r=0}^{i}\sum_{t=0}^{j}\binom{i}{r}\binom{j}{t}
\Big(-\frac{\beta_2X}{\beta_{12}}\Big)^{i-r}\Big(\frac{\beta_1X}{\beta_{12}}\Big)^{j-t}M_{r+t},\quad
M_{n}=\begin{cases}\Gamma(\frac{n+1}{2})\,\beta_{12}^{-\frac{n+1}{2}} & n\ \mathrm{even}\\0& n\ \mathrm{odd}\end{cases}
\label{eq:s1d}
\end{equation}

Therefore, the overlap for two RBSs $\phi_1$ and $\phi_2$ reads as:
\begin{equation}
S^{(\bl_1\bl_2)}_{12}(\uk)=\sum_{\uh}e^{2\pi\ii \uh\cdot\uk}e^{-\mu|\bR_{\uh}|^2}\prod_{i=1}^3
s_{\ell_{1,i}\ell_{2,i}}\big((\bR_{\uh})_i\big),
\end{equation}
which can be recast in terms of $\vartheta$ derivatives by Lemma~\ref{lem:theta}:
\begin{equation}
S^{(\bl_1\bl_2)}_{12}(\uk)=e^{-2\pi\ii (\uw_2-\uw_1)\cdot\uk}\prod_{i}
s_{\ell_{1,i}\ell_{2,i}}\Big(-\frac{1}{2\pi\ii }\D_i \Big)\ratthe{\uw_2-\uw_1}{\zz}(\uk|\OO_\mu).
\label{eq:Sgen}
\end{equation}
Since
\begin{align}
\prod_i\D_i^{n_i}\,\ratthe{\ua}{\zz}(\uk|\OO_\mu)&=\sum_{\uh}\big(2\pi\ii\,\TT(\uh+\ua)\big)^{\bm n}e^{-\mu|\TT(\uh+\ua)|^2}e^{2\pi\ii(\uh+\ua)\cdot\uk},
\end{align}
all Cartesian components of a shell pair are obtained from a single table of $\vartheta$-derivatives, evaluated in one pass of the
series (direct or Jacobi-transformed, whichever converges faster).

For identical functions ($\uw_1=\uw_2$, $\beta_1=\beta_2=\beta$, $\bl_1=\bl_2=\bl$): $\mu=\beta/2$, $\bR_{\uh}=-\TT \uh$,
and per Cartesian component
\begin{align*}
\int dy\,(y+\tfrac X2)^{\ell}(y-\tfrac X2)^{\ell}e^{-2\beta y^2}=\sum_{n}\binom{\ell}{n}(-\tfrac{X^2}{4})^n
\Gamma(\ell-n+\tfrac12)(2\beta)^{-(\ell-n+\frac12)}.
\end{align*}
Using
$\Gamma(r+\tfrac12)(2\beta)^{-r-\frac12}=(\pi/2\beta)^{1/2}(2r-1)!!\,(4\beta)^{-r}$:
\begin{equation}
S^{(\bl)}_{\uk}=\Big(\frac{\pi}{2\beta}\Big)^{3/2}(4\beta)^{-|\bl|}\sum_{\bm m\le\bl}(-\beta)^{|\bm m|}
\binom{\bl}{\bm m}\Big[\prod_i(2\ell_i-2m_i-1)!!\Big](2\pi\ii )^{-2|\bm m|}\prod_i\D_i^{2m_i}\,
\vartheta\big(\uk\big|\tfrac12\OO\big).
\label{eq:Sdiag}
\end{equation}

Similarly for the kinetic energy matrix elements one proceeds by factorising each Cartesian direction:
\begin{equation}
-\tfrac12\partial_y^2\big(y^{\ell}e^{-\beta y^2}\big)=\Big[-\tfrac12\ell(\ell-1)y^{\ell-2}
+\beta(2\ell+1)y^{\ell}-2\beta^2y^{\ell+2}\Big]e^{-\beta y^2},
\label{eq:kin1d}
\end{equation}
hence, with $\bm e_i = \left\{ \delta_{i,k}\right\}_{k=1}^3$ the Cartesian basis vectors,
\begin{equation}
T^{(\bl_1\bl_2)}_{12}(\uk)=\sum_{i=1}^3\Big[\beta_2(2\ell_{2,i}+1)S^{(\bl_1,\bl_2)}_{12}
-2\beta_2^2S^{(\bl_1,\bl_2+2\bm e_i)}_{12}-\tfrac12\ell_{2,i}(\ell_{2,i}-1)S^{(\bl_1,\bl_2-2\bm e_i)}_{12}\Big](\uk)
\label{eq:Tgen}
\end{equation}
with each $S$ as given in Eq.~\eqref{eq:Sgen}.


For the kinetic energy, Eq.~\eqref{eq:kin1d} applied to the McMurchie-Davidson Gaussian expansion defines the one-dimensional polynomial
\begin{equation}
\hat\tau^{ij}(X)=\beta_2(2j+1)\,\hat E^{i,j}_0(X)-2\beta_2^2\,\hat E^{i,j+2}_0(X)-\tfrac12j(j-1)\,\hat E^{i,j-2}_0(X),
\end{equation}
and Eq.~\eqref{eq:Tgen} becomes
\begin{equation}
T^{(\bl_1\bl_2)}_{12}(\uk)=\Big(\frac{\pi}{\beta_{12}}\Big)^{3/2}e^{-2\pi\ii(\uw_2-\uw_1)\cdot\uk}
\sum_{i=1}^3\Big[\hat\tau^{\ell_{1,i}\ell_{2,i}}\prod_{j\neq i}\hat E^{\ell_{1,j}\ell_{2,j}}_0\Big]\Big(-\frac{\D}{2\pi\ii}\Big)\,
\ratthe{\uw_2-\uw_1}{\zz}(\uk|\OO_\mu)
\label{eq:TgenE}
\end{equation}
The operator is a polynomial of degree $\ell_{1,i}+\ell_{2,i}+2$ in $\D_i$ (degree $\ell_{1,i}+\ell_{2,i}$ for the overlap); for $\bl_1=\bl_2=\bzero$,
$\hat\tau^{00}=\beta_2-2\beta_2^2\hat E^{02}_0$ with $\hat E^{02}_0=\beta_1^2X^2/\beta_{12}^2+1/(2\beta_{12})$, and Eq.~\eqref{eq:TgenE} reduces to the
$s-s$ closed form of Eq.~\eqref{eq:kin_ss}.
Neither the overlap nor the kinetic energy matrix elements expression requires commensurate exponents.

\subsection{Electron--nucleus attraction}\label{app:vne}
For a generic basis set with non-commensurate exponents, the electron-nuclear interaction potential gets written by Lemma~\ref{lem:unfold}, Eq.~\eqref{eq:herm} and taking the derivative out of the spatial integral as:
\begin{equation}
V^{(\bl_1\bl_2)}_{12}(\uk)=-\Big(\frac{\pi}{\beta_{12}}\Big)^{3/2}\sum_CZ_C\sum_{\uh}e^{2\pi\ii\uh\cdot\uk}e^{-\mu|\bR_{\uh}|^2}
\sum_{\bt\le\bl_1+\bl_2}\hat E^{\bl_1\bl_2}_{\bt}(\bR_{\uh})\;\partial^{\bt}\Psi^{\rm reg}_{\beta_{12}}\big(\TT(\uP_{\uh}-\uw_C)\big)
\label{eq:VgenPI}
\end{equation}
which reduces to Eq.~\eqref{eq:Vss} for $\bl_1=\bl_2=\bzero$. The derivatives of the regularised kernel follow from
Eq.~\eqref{eq:ewald_q} term by term with the definitions $\ua=\TT^{-1}\bQ$ and $\bkap_{\ug}={}^t\TT^{-1}\ug$:
\begin{multline}
\partial^{\bt}\Psi^{\rm reg}_\rho(\bQ)=\sum_{\uL}\Big[R_{\bt}(\rho;\bQ-\TT\uL)-R_{\bt}(u_0^2;\bQ-\TT\uL)\Big]\\
+\frac{1}{\pi V}\sum_{\ug\neq\zz}\big(2\pi\ii\bkap_{\ug}\big)^{\bt}\frac{e^{2\pi\ii\ug\cdot\ua}e^{-\pi^2|\bkap_{\ug}|^2/u_0^2}}{|\bkap_{\ug}|^2}
-\delta_{\bt,\bzero}\frac{\pi}{V}\Big(\frac{1}{u_0^2}-\frac{1}{\rho}\Big),
\label{eq:dPsi}
\end{multline}
with $R_{\bt}(\alpha;\bm y)=\partial^{\bt}_{\bm y}\operatorname{erf}(\sqrt\alpha|\bm y|)/|\bm y|$ the Hermite Coulomb integrals of
McMurchie and Davidson: $R_{\bt}=R^{(0)}_{\bt}$, generated from the Boys functions $F_n$ by
\begin{equation}
R^{(n)}_{\bzero}(\alpha;\bm y)=2\sqrt{\frac{\alpha}{\pi}}\,(-2\alpha)^nF_n(\alpha|\bm y|^2),\qquad
R^{(n)}_{\bt+\bm e_i}=t_i\,R^{(n+1)}_{\bt-\bm e_i}+y_i\,R^{(n+1)}_{\bt}.
\end{equation}
The recursion does not involve $\alpha$, so it can be run once on the difference of the seeds  for $\alpha=\rho$ and $\alpha=u_0^2$, $R^{(n)}_{\bzero}(\rho;\bm y)-R^{(n)}_{\bzero}(u_0^2;\bm y)$: it is linear, and $\alpha$ enters only through the seeds. Equivalently, in the representation~\eqref{eq:Psitheta} the derivative acts term by term on the $\vartheta$-series,
$\partial^{\bt}e^{-u^2|\bm y|^2}=\prod_i(-u)^{t_i}H_{t_i}(uy_i)\,e^{-u^2|\bm y|^2}$, and the $u$-integral
reproduces the Boys recursion; the result~\eqref{eq:dPsi} is independent of $u_0$ for every $\bt$.

If one is dealing with a commensurate electron pair, one can set $\beta_1=n_1\beta_0$, $\beta_2=n_2\beta_0$, $m=n_1+n_2$ and use the conventions of Prop.~\ref{prop:pgpt}, with the label $3$ replaced by $2$.
Since in the proof of Prop.~\ref{prop:pgpt} the relative vector of the image pair $(\un,\un+\uh)$ is $-\TT(\uh+\Delta\uw)$ and does not depend on $\un$, the Hermite coefficient gets bundled with the coset characteristic function:
\begin{equation}
\overline{\phi^{(\bl_1)}_{\uk_1}(\uc|\uw_1,\beta_1)}\;\phi^{(\bl_2)}_{\uk_2}(\uc|\uw_2,\beta_2)
=\sum_{\bt\le\bl_1+\bl_2}\;\sum_{\unu\in\Zm m}C^{\bt}_{\uq}(\unu)\;\partial^{\bt}_{\bP}\,\phi^{(\bzero)}_{\uq}(\uc|\ual_{\unu},\beta_{12}),
\label{eq:pgptl}
\end{equation}
the derivative being taken with respect to the Cartesian centre $\bP=\TT\ual$ of the RBS, with the Hermite coset weights
\begin{align}
C^{\bt}_{\uq}(\unu)&=\sum_{\uj\in\Z^3}e^{2\pi\ii(\unu+m\uj)\cdot\uk_2}\,e^{-2\pi\ii n_2\uj\cdot\uq}\,e^{-\mu|\TT(\unu+m\uj+\Delta\uw)|^2}\,
\hat E^{\bl_1\bl_2}_{\bt}\big(-\TT(\unu+m\uj+\Delta\uw)\big)
\label{eq:Ctsum}\\
&=e^{-2\pi\ii\Delta\uw\cdot\uk_2}\,e^{2\pi\ii\frac{n_2}{m}(\unu+\Delta\uw)\cdot\uq} 
\hat E^{\bl_1\bl_2}_{\bt}\Big(-\frac{m}{2\pi\ii}\D_{\uz}\Big)\ratthe{\frac{1}{m}(\unu+\Delta\uw)}{\zz}\big(\uz\,\big|\,n_1n_2m\OOz\big)
\Big|_{\uz=n_1\uk_2+n_2\uk_1}.
\label{eq:Ct}
\end{align}
	For $\bl_1=\bl_2=\bzero$ the Hermite coefficient is $\hat E=1$, and Eqs.~\eqref{eq:Ctsum}--\eqref{eq:Ct} reduce to Eqs.~\eqref{eq:Cnu-sum}--\eqref{eq:Cnu}.
	The substitution in~\eqref{eq:Ct} follows from $\unu+m\uj+\Delta\uw=m(\uj+\ua)$, $\ua=(\unu+\Delta\uw)/m$, and from the fact that $\partial_{z_j}$ brings down $2\pi\ii(\uj+\ua)_j$, so that $\D_{\uz}$, the operator $\D$ of Lemma~\ref{lem:theta} with $\partial_{\uk}\to\partial_{\uz}$, brings down $2\pi\ii\,\TT(\uj+\ua)$.
	At $\uq=\zz$ ($\uk_1=\uk_2=\uk$, $\uz=m\uk$) the kernel $\Psi^{\rm reg}_{\beta_{12}}$ is lattice periodic, the shift $n_2\uj$ of the centroids drops out, and the image sum in~\eqref{eq:VgenPI} folds exactly into $m^3$ terms:
\begin{equation}
V^{(\bl_1\bl_2)}_{12}(\uk)=-\Big(\frac{\pi}{\beta_{12}}\Big)^{3/2}\sum_CZ_C\sum_{\bt\le\bl_1+\bl_2}\;\sum_{\unu\in\Zm m}C^{\bt}_{\zz}(\unu)\;
\partial^{\bt}\Psi^{\rm reg}_{\beta_{12}}\big(\TT(\ual_{\unu}-\uw_C)\big).
\label{eq:VgenSL}
\end{equation}
The same weights $C^{\bt}_{\zz}(\unu)$ serve every nucleus and, through Eq.~\eqref{eq:pgptl}, the pair densities of the ERIs that are reported next.

\subsection{Electron repulsion integrals}\label{app:eri}
The two pair densities $(i,j)=(1,3)$ and $(2,4)$ are expanded as in Eq.~\eqref{eq:herm}, with the labels $(1,2)$ replaced by $(i,j)$: $\beta_{ij}=\beta_i+\beta_j$, $\mu_{ij}=\beta_i\beta_j/\beta_{ij}$, $\bR^{(ij)}_{\uh}=\TT(\uw_i-\uw_j-\uh)$, $\uP^{(ij)}_{\uh}=(\beta_i\uw_i+\beta_j(\uw_j+\uh))/\beta_{ij}$, as in Eq.~\eqref{eq:pairdens}, and Hermite coefficients $\hat E^{\bl_i\bl_j}_{\bt}(\bR^{(ij)}_{\uh})$.
	The momentum transfers are $\uq=\uk_3-\uk_1$ and $\uq'=\uk_4-\uk_2\equiv-\uq$ modulo $\Z^3$, as in sec.~\ref{sec:ERI}, and $\rho=\beta_{13}\beta_{24}/(\beta_{13}+\beta_{24})$.
	The Coulomb interaction of two $s$-type RBSs $\phi^{(\bzero)}_{\uq}(\cdot|\ual,\beta_{13})$ and $\phi^{(\bzero)}_{\uq'}(\cdot|\ual',\beta_{24})$, $\uq+\uq'\in\Z^3$, one coordinate in the cell and the other in $\R^3$, is $(\pi^2/(\beta_{13}\beta_{24}))^{3/2}\Psi_{\rho,\uq}(\TT(\ual-\ual'))$ with the Bloch-periodic kernel $\Psi_{\rho,\uq}$ of Eq.~\eqref{eq:psitheta_q} which reduces to $\Psi_\rho$ of sec.~\ref{sec:vne} for $\uq=\zz$.
	Its regularised derivatives are those of Eq.~\eqref{eq:dPsi} with the phases $e^{-2\pi\ii\uL\cdot\uq}$ in the real-space sum, with $\bkap_{\ug}$ replaced by ${}^t\TT^{-1}(\ug-\uq)$ and $e^{2\pi\ii\ug\cdot\ua}$ by $e^{2\pi\ii(\ug-\uq)\cdot\ua}$ in the reciprocal sum, which runs over $\ug\neq\uq$; the constant $-\delta_{\bt,\bzero}\frac{\pi}{V}\big(\frac{1}{u_0^2}-\frac1\rho\big)$ is present only for $\uq\in\Z^3$, as in Eq.~\eqref{eq:ewald_q}.

	Each pair density is expanded according to Eq.~\eqref{eq:herm}.
	The kernel depends on the Cartesian centres $\TT\uP^{(13)}_{\uh_1}$ and $\TT\uP^{(24)}_{\uh_2}$ of the two Hermite Gaussians only through their difference $\bQ=\TT(\uP^{(13)}_{\uh_1}-\uP^{(24)}_{\uh_2})$, which implies the sign $(-1)^{|\bt_2|}$ for derivatives with respect to the second centre.
	The resulting expression for the pair-image form then is:
\begin{multline}
\langle1 \, 2|3\, 4\rangle=\Big(\frac{\pi^2}{\beta_{13}\beta_{24}}\Big)^{3/2}\sum_{\uh_1,\uh_2}e^{2\pi\ii(\uh_1\cdot\uk_3+\uh_2\cdot\uk_4)}\,
e^{-\mu_{13}|\bR^{(13)}_{\uh_1}|^2-\mu_{24}|\bR^{(24)}_{\uh_2}|^2}\\
\times\sum_{\bt_1,\bt_2}(-1)^{|\bt_2|}\,\hat E^{\bl_1\bl_3}_{\bt_1}(\bR^{(13)}_{\uh_1})\,\hat E^{\bl_2\bl_4}_{\bt_2}(\bR^{(24)}_{\uh_2})\;
\partial^{\bt_1+\bt_2}\Psi^{\rm reg}_{\rho,\uq}\big(\TT(\uP^{(13)}_{\uh_1}-\uP^{(24)}_{\uh_2})\big).
\label{eq:eriPI}
\end{multline}

Whereas if one introduces a commensurate basis set with $\beta_i=n_i\beta_0$, $m_i=n_i+n_{i+2}$, Eq.~\eqref{eq:pgptl} for both pairs 
give
\begin{align}
\langle1 \, 2|3 \, 4\rangle={}&\pref\sum_{\bt_1,\bt_2}(-1)^{|\bt_2|}
\sum_{\unu_1\in\Zm{m_1}}\sum_{\unu_2\in\Zm{m_2}}C^{(13),\bt_1}_{\uq}(\unu_1)\,C^{(24),\bt_2}_{\uq'}(\unu_2) \nonumber \\
&\times\partial^{\bt_1+\bt_2}\Psi^{\rm reg}_{\rho,\uq}\big(\TT(\ual^{(13)}_{\unu_1}-\ual^{(24)}_{\unu_2})\big)
\label{eq:eriSL}
\end{align}
where $C^{(13),\bt}_{\uq}(\unu)$ and $\ual^{(13)}_{\unu}$ are given by Eqs.~\eqref{eq:Ctsum}--\eqref{eq:Ct} with the labels $(1,2)$ replaced by $(1,3)$, at $(\uk_1,\uk_3)$, and likewise
$C^{(24),\bt}_{\uq'}(\unu)$ and $\ual^{(24)}_{\unu}$ for $(2,4)$ at $(\uk_2,\uk_4)$, and $\rho=\gamma/M^2=m_1m_2\beta_0/M$ as in sec.~\ref{sec:ERI}.
	Unfolding the cosets with~\eqref{eq:Ctsum} gives back~\eqref{eq:eriPI} term by term.
	As for $s$ functions, the kernel depends on $(\unu_1,\unu_2)$ only through $\ual^{(13)}_{\unu_1}-\ual^{(24)}_{\unu_2}$, which lies on the grid $\ub+\frac1L\Z^3$, with $\ub$, $l_i=m_i/g_i$ and $L=\operatorname{lcm}(l_1,l_2)$ as in sec.~\ref{sec:ERI}: for each pair $(\bt_1,\bt_2)$ the double coset sum is a cyclic convolution on $\ZL$ with the table
$K_{\bt}(\ux)=e^{2\pi\ii\uq\cdot(\ub+\ux/L)}\,\partial^{\bt}\Psi^{\rm reg}_{\rho,\uq}\big(\TT(\ub+\ux/L)\big)$, $\bt=\bt_1+\bt_2$, which depends only on the sum of the two Hermite indices.
	A Cartesian pair has $\prod_i(\ell_{1,i}+\ell_{2,i}+1)$ Hermite components (at most 12 for two $d$ functions), so a $(dd|dd)$ class needs tables up to $|\bt|=8$ and up to $12\times12$ Hermite products per Cartesian quadruple; the characteristic functions $C^{\bt}_{\uq}(\unu)$ are computed once per shell pair from the derivatives of the $m^3$
$\vartheta$-functions in Eq.~\eqref{eq:Ct}.

The pair-image form~\eqref{eq:eriPI}  holds for every $0<u_0\le\sqrt\rho$ in the regularised kernel~\eqref{eq:ewald_q}.
	In the HF implementation (sec.~\ref{sec:impl_hf}) $u_0$ is fixed by one global parameter $\omega$, which splits the Coulomb operator as $1/r=\operatorname{erfc}(\omega r)/r+\operatorname{erf}(\omega r)/r$.
	Between two Hermite Gaussians of exponents $\beta_{13}$ and $\beta_{24}$ the long-range part $\operatorname{erf}(\omega r)/r$ becomes $\operatorname{erf}(u_\omega r)/r$, with
\begin{equation}
\frac{1}{u_\omega^2}=\frac{1}{\beta_{13}}+\frac{1}{\beta_{24}}+\frac{1}{\omega^2}=\frac{1}{\rho}+\frac{1}{\omega^2},
\label{eq:uomega}
\end{equation}
so the split of the operator at $\omega$ is the split~\eqref{eq:ewald_q} of the kernel at the quadruple-dependent $u_0=u_\omega<\sqrt\rho$.
	The Gaussian factor of the reciprocal sum then factorises, $e^{-\pi^2|\bkap|^2/u_\omega^2}=e^{-\pi^2|\bkap|^2/\beta_{13}}e^{-\pi^2|\bkap|^2/\beta_{24}}e^{-\pi^2|\bkap|^2/\omega^2}$, and the first two factors belong to the image structure factors $\hat\rho^{(ij)}(\ug)$ of Eq.~\eqref{eq:isf} (App.~\ref{app:herm}), so that Eq.~\eqref{eq:eriPI} reads
\begin{multline}
\langle12|34\rangle=\Big(\frac{\pi^2}{\beta_{13}\beta_{24}}\Big)^{3/2}\bigg\{\sum_{\uh_1,\uh_2}e^{2\pi\ii(\uh_1\cdot\uk_3+\uh_2\cdot\uk_4)}\,
e^{-\mu_{13}|\bR^{(13)}_{\uh_1}|^2-\mu_{24}|\bR^{(24)}_{\uh_2}|^2}\\
\times\sum_{\bt_1,\bt_2}(-1)^{|\bt_2|}\,\hat E^{\bl_1\bl_3}_{\bt_1}(\bR^{(13)}_{\uh_1})\,\hat E^{\bl_2\bl_4}_{\bt_2}(\bR^{(24)}_{\uh_2})\\
\times\sum_{\uL}e^{-2\pi\ii\uL\cdot\uq}\Big[R_{\bt_1+\bt_2}(\rho;\bQ-\TT\uL)-R_{\bt_1+\bt_2}(u_\omega^2;\bQ-\TT\uL)\Big]\\
+\frac{1}{\pi V}\sum_{\ug\neq\uq}\hat\rho^{(13)}(\ug)\,\hat\rho^{(24)}(\ug)\,\frac{e^{-\pi^2|\bkap_{\ug}|^2/\omega^2}}{|\bkap_{\ug}|^2}
-\sum_{\um \in \Z^3}\delta_{\uq, \um}\,\frac{\pi}{V\omega^2}\,\hat\rho^{(13)}(\uq)\,\hat\rho^{(24)}(\uq)\bigg\},
\label{eq:ERIsplit}
\end{multline}
with $\bQ=\TT(\uP^{(13)}_{\uh_1}-\uP^{(24)}_{\uh_2})$, $\bkap_{\ug}={}^t\TT^{-1}(\ug-\uq)$ and $R_{\bt}$ the Hermite Coulomb integrals of Eq.~\eqref{eq:dPsi}, generated from Boys functions. 
	The first two lines are the short-range part, summed in real space; the last line is the long-range part, summed in reciprocal space, and the constant follows from $1/u_\omega^2-1/\rho=1/\omega^2$.
	At $\bkap=\zz$ only $\bt=\bzero$ survives in Eq.~\eqref{eq:isf}, so $\hat\rho^{(ij)}(\uq)=\sum_{\uh}e^{2\pi\ii\uh\cdot\uk_j}e^{-\mu_{ij}|\bR^{(ij)}_{\uh}|^2}\hat E^{\bl_i\bl_j}_{\bzero}(\bR^{(ij)}_{\uh})$ is the charge of the pair density in units of $(\pi/\beta_{ij})^{3/2}$, i.e.\ its overlap divided by $(\pi/\beta_{ij})^{3/2}$.
	In the SCF the short-range part is dropped when both pairs are diffuse ($\beta_{13},\beta_{24}\le\beta_{\rm dif}$, sec.~\ref{sec:isf}): this is the limit $\omega\to\infty$, $u_\omega=\sqrt\rho$, in which Eq.~\eqref{eq:ERIsplit} reduces to Eq.~\eqref{eq:recSpace}.
	The ERI route of sec.~\ref{sec:isf} does not use $\omega$: it takes $u_0=\sqrt\rho$ for every quadruple with a diffuse pair and the fixed $u_0=u_c$ for the compact ones.
	The term $\ug=\uq$ removed for $\uq\in\Z^3$ cancels in $V_{ee}+V_{ne}+E_{nn}$ for a neutral cell; the constants $\propto\pi/(V\omega^2)$ are kept so that each of $V_{ne}$, $J$ and $E_{nn}$ is separately independent of $\omega$.
	That independence is the central test of the implementation, the real-space and reciprocal-space parts being coded separately.


\begin{tocentry}
\includegraphics[width=8.7cm]{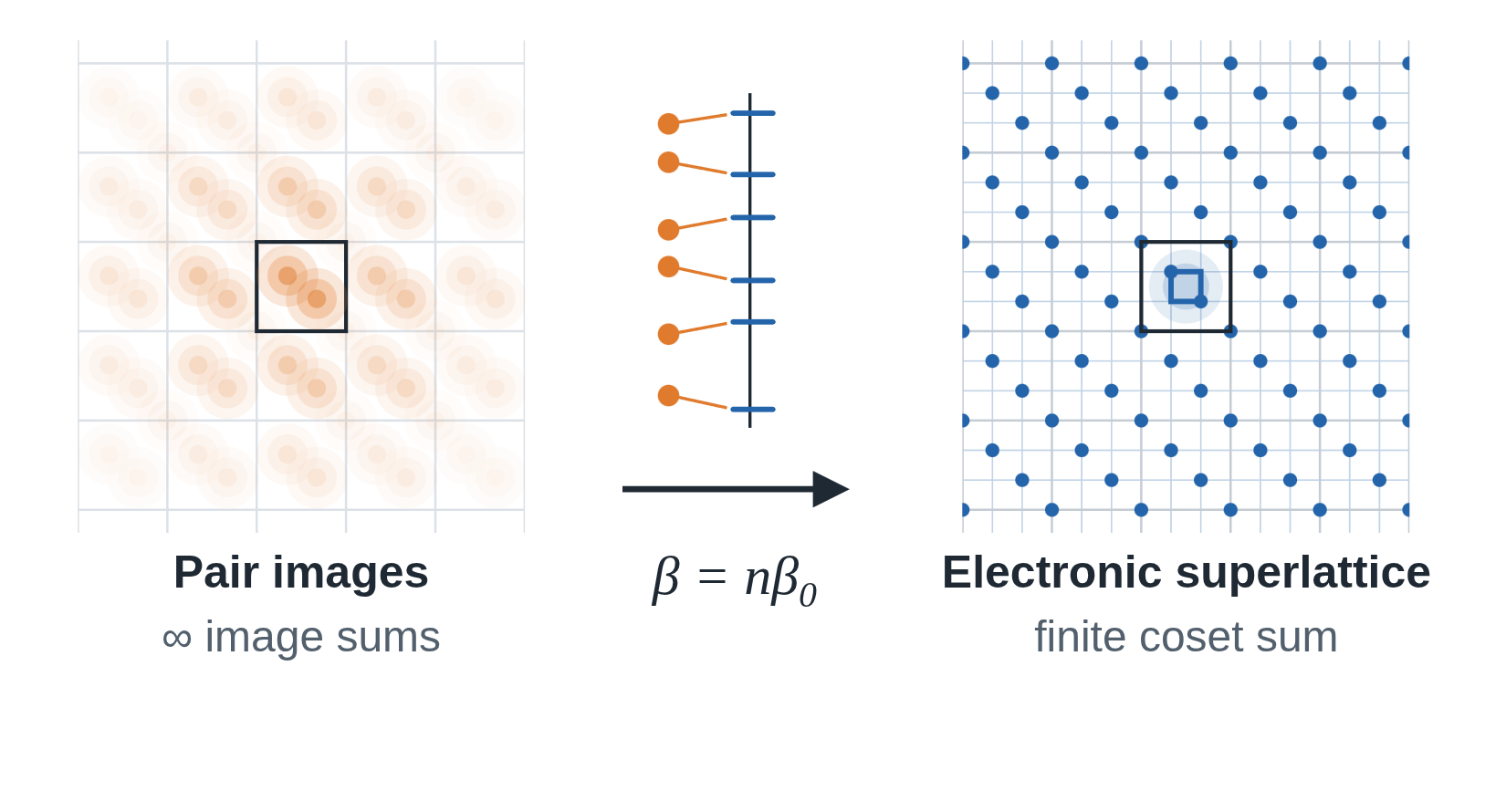} 
\end{tocentry}

\providecommand{\latin}[1]{#1}
\makeatletter
\providecommand{\doi}
  {\begingroup\let\do\@makeother\dospecials
  \catcode`\{=1 \catcode`\}=2 \doi@aux}
\providecommand{\doi@aux}[1]{\endgroup\texttt{#1}}
\makeatother
\providecommand*\mcitethebibliography{\thebibliography}
\csname @ifundefined\endcsname{endmcitethebibliography}
  {\let\endmcitethebibliography\endthebibliography}{}

\end{document}


\section*{Snapped basis sets and SCF reference energies}

All calculations of Figs.1-3 of the main text use the 6-31G* basis set with Cartesian $d$ functions and its published contraction coefficients, in
which every primitive with $\beta\le3$\,bohr$^{-2}$ is replaced by an integer multiple of a common unit, $\beta=n\,\beta_0$; primitives with
$\beta>3$\,bohr$^{-2}$ (core and tight valence) are unchanged. 
	For diamond $\beta_0=1.006\times0.1687=0.16973$\,bohr$^{-2}$ ($0.1687$ is the outer $sp$ exponent of carbon), with $n\in\{1,3,5,11\}$ and a largest shift of $-6.44$\,\%. 
	For h-BN one unit serves both elements, so that boron-nitrogen pairs are commensurate as well: $\beta_0=0.04426$\,bohr$^{-2}$, with $n\in\{3,8,14,28,49\}$ for B and $\{5,18,63\}$ for N and a largest shift of $+4.77$\,\%. 
	This gives 36 commensurate Cartesian primitives per cell for diamond and 37 for h-BN, which form the h-BN test block described below.
	 
	Against the parent 6-31G*, the snapped sets
raise the Hartree-Fock energy by 0.60\,m$E_h$ per atom for diamond ($k$ meshes $3^3$-$5^3$), measured for the set in which every primitive with $\beta\le10$\,bohr$^{-2}$ is snapped with the same unit ($n$ up to 55; the set used here keeps the primitives 3.164, 7.868 and 9.287\,bohr$^{-2}$ at their published values and was not compared separately), and by 0.04--0.06\,m$E_h$ per atom
for bulk h-BN (P6$_3$/mmc, AA$'$ stacking, $a=2.504$\,\AA, $c=6.6612$\,\AA; meshes $2\times2\times1$ and $3\times3\times1$), from PySCF single points. 

	Tables~\ref{tab:basC}--\ref{tab:basN} list the basis sets as used; Table~\ref{tab:scf} compares the self-consistent energies whose densities enter Fig.~1 with PySCF.

Geometries: diamond primitive cell, $a=3.567$\,\AA, C at $(0,0,0)$ and $(\tfrac14,\tfrac14,\tfrac14)$; h-BN monolayer, $a=2.504$\,\AA,
B at $(\tfrac13,\tfrac23,0)$ and N at $(\tfrac23,\tfrac13,0)$, cell height $c=10$ and $30$\,\AA.

\section*{Test cases, thresholds and integral routes}
\paragraph{h-BN: the diffuse block.}
The h-BN timings of Figs.~1-3 and Table~1 of the main text refer to the diffuse block of the monolayer: the 37 snapped primitives of
Tables~\ref{tab:basB} and~\ref{tab:basN}, i.e.\ every primitive with $\beta\le3$\,bohr$^{-2}$, taken uncontracted, one basis function per
Cartesian primitive. Boron contributes 19 functions ($s$ with $n=3,8,28,49$; $p$ with $n=3,8,28$; $d$ with $n=14$) and nitrogen 18
($s$ and $p$ with $n=5,18,63$; $d$ with $n=18$). Every pair exponent is $\beta_{ij}=\beta_i+\beta_j=(n_i+n_j)\beta_0$, the largest being $126\,\beta_0=5.58$\,bohr$^{-2}$, below
$\beta_{\rm dif}=10$\,bohr$^{-2}$, so all $37^2=1369$ pairs are diffuse and commensurate: the block is the diffuse-diffuse part of the full h-BN basis, isolated from the pairs that contain the unsnapped primitives. The folds of Eq.~(43) of the main text have lengths
$l_i=m_i/g_i$ up to 71 ($n_i=8$, $n_{i+2}=63$, $m_i=71$) in the plane of the layer and 1 along the vacuum direction. 



\paragraph{Ewald split of the pair-image route.}
The pair-image route (Section~3.3 of the main text) evaluates every quadruple with the regularised kernel of Eq.~(38), whose real-space
and reciprocal-space sums are split at a parameter $u_0\le\sqrt\rho$. The value of $u_0$ does not change the result; it only moves work
between the two sums, and it is chosen per quadruple. 

The pairs of the basis are grouped into classes, and class $P$ carries
\begin{equation*}
u_P=\min\!\big(u_{0f}\,(\beta_P/2)^{1/2},\;u_{\rm cap}\,u_{\min}\big),\qquad u_{0f}=0.9,\quad u_{\rm cap}=4,
\end{equation*}
where $\beta_P$ is the smallest primitive pair exponent $\beta_{ij}=\beta_i+\beta_j$ of the class and $u_{\min}=u_{0f}(\beta_{\min}/2)^{1/2}$ is
the value for the smallest pair exponent $\beta_{\min}$ of the basis; $u_P$ is then rounded down to the nearest of the levels $u^{(b)}=2^{b/2}u_{\min}$,
$b=0,1,2,\dots$ A quadruple whose pairs $(13)$ and $(24)$ belong to the classes $P_1$ and $P_2$ uses $u_0=\min(u_{P_1},u_{P_2})$. Since
$\beta_{P_1}\le\beta_{13}$, $\beta_{P_2}\le\beta_{24}$ and $\rho=\beta_{13}\beta_{24}/(\beta_{13}+\beta_{24})\ge\tfrac12\min(\beta_{13},\beta_{24})$
(for commensurate pairs $\beta_{13}=m_1\beta_0$, $\beta_{24}=m_2\beta_0$ and $\rho=m_1m_2\beta_0/(m_1+m_2)$), this gives
$u_0\le u_{0f}\sqrt\rho<\sqrt\rho$: the short-range kernel
$[\operatorname{erf}(\sqrt\rho\,r)-\operatorname{erf}(u_0r)]/r$ is positive and decays like $\operatorname{erfc}(u_0r)/r$ for every
quadruple, and quadruples of tight pairs keep a short real-space range instead of inheriting that of the most diffuse pair. 

The real-space sum is cut at $r_{\rm cut}=x/u_0$ and the reciprocal sum at $\kappa_{\max}=u_0x/\pi$, with $x$ the root of
$e^{-x^2}(2x)^{\ell_{\rm tot}}=\mathsf{btol}$ and $\ell_{\rm tot}=|\bm\ell_1|+|\bm\ell_2|+|\bm\ell_3|+|\bm\ell_4|$ the highest Hermite order of the
quadruple; the pair images are truncated as in Section~3.1. 

The reciprocal sums are accumulated level by level: level $b$ carries the weight
$\big[e^{-\pi^2\kappa^2/(u^{(b)})^2}-e^{-\pi^2\kappa^2/(u^{(b-1)})^2}\big]/\kappa^2$ on $|\bm\kappa|\le\kappa_{\max}(u^{(b)})$ (level 0:
$e^{-\pi^2\kappa^2/u_{\min}^2}/\kappa^2$), so that a quadruple with $u_0=u^{(b)}$ receives the telescoped sum of levels $0$ to $b$ and the
structure factors of each pair are computed once, on the largest sphere needed. 
	The constant term of Eq.~(38) is taken with the quadruple's own $u_0$. 
	In the class-resolved runs of Fig.~3 each set of classes is a separate run, so there $u_{\min}$ is that of the set. 
	The short- and long-range parts of the pair-image time in Fig.~2 are the two sums of this split.

\paragraph{Image structure-factor and superlattice routes.}
Both routes use the either-diffuse rule of Section~3.5 of the main text with $\beta_{\rm dif}=10$\,bohr$^{-2}$. A quadruple with at
least one diffuse pair is evaluated entirely in reciprocal space: $u_0=\sqrt\rho$ in Eq.~(38), so that the real-space sum and the
constant term vanish, and the reciprocal sum is cut where $e^{-\pi^2\kappa^2/\rho}$ falls below $\mathsf{btol}$. Quadruples of two
compact pairs, collapsed pairs included, are evaluated in the pair-image form at the fixed split $u_0=u_c=1$\,bohr$^{-1}$. The two routes
differ only in the structure factors of the commensurate pairs: image sums in the first, the folds of Eq.~(43) in the second. In the
h-BN block every quadruple is diffuse, so the comparison isolates the structure factors; in diamond the compact quadruples and the
pairs that contain unsnapped primitives are treated identically by both routes.

\begin{table}[htbp]\centering\small
\caption{Snapped 6-31G* for carbon (diamond), $\beta_0=0.1697266864$\,bohr$^{-2}$. Empty $n$: primitive not snapped. $^{a}$Value as used in BandITS and in the PySCF comparison; the PySCF library lists $457.36951$.}\label{tab:basC}
\begin{tabular}{@{}llrrrrr@{}}\toprule
shell & $\beta$ (bohr$^{-2}$) & $c_s$ & $c_p$ & $n$ & $\beta_{\rm 6\text{-}31G^*}$ & shift (\%)\\\midrule
S (6) & 3047.5249 & 0.0018347 &  &  &  & \\
 & 457.36952$^{a}$ & 0.0140373 &  &  &  & \\
 & 103.94869 & 0.0688426 &  &  &  & \\
 & 29.210155 & 0.2321844 &  &  &  & \\
 & 9.286663 & 0.4679413 &  &  &  & \\
 & 3.163927 & 0.362312 &  &  &  & \\
SP (3) & 7.8682724 & $-$0.1193324 & 0.0689991 &  &  & \\
 & 1.8669935504 & $-$0.1608542 & 0.316424 & 11 & 1.8812885 & $-$0.76\\
 & 0.5091800592 & 1.1434564 & 0.7443083 & 3 & 0.5442493 & $-$6.44\\
SP (1) & 0.1697266864 & 1 & 1 & 1 & 0.1687144 & $+$0.60\\
D (1) & 0.848633432 & 1 &  & 5 & 0.8 & $+$6.08\\
\bottomrule\end{tabular}
\end{table}

\begin{table}[htbp]\centering\small
\caption{Snapped 6-31G* for boron (h-BN), $\beta_0=0.0442649864$\,bohr$^{-2}$.}\label{tab:basB}
\begin{tabular}{@{}llrrrrr@{}}\toprule
shell & $\beta$ (bohr$^{-2}$) & $c_s$ & $c_p$ & $n$ & $\beta_{\rm 6\text{-}31G^*}$ & shift (\%)\\\midrule
S (6) & 2068.8823 & 0.0018663 &  &  &  & \\
 & 310.64957 & 0.0142515 &  &  &  & \\
 & 70.683033 & 0.0695516 &  &  &  & \\
 & 19.86108 & 0.2325729 &  &  &  & \\
 & 6.2993048 & 0.4670787 &  &  &  & \\
 & 2.1689843336 & 0.3634314 &  & 49 & 2.127027 & $+$1.97\\
SP (3) & 4.727971 & $-$0.1303938 & 0.0745976 &  &  & \\
 & 1.2394196192 & $-$0.1307889 & 0.3078467 & 28 & 1.1903377 & $+$4.12\\
 & 0.3541198912 & 1.1309444 & 0.7434568 & 8 & 0.3594117 & $-$1.47\\
SP (1) & 0.1327949592 & 1 & 1 & 3 & 0.1267512 & $+$4.77\\
D (1) & 0.6197098096 & 1 &  & 14 & 0.6 & $+$3.28\\
\bottomrule\end{tabular}
\end{table}

\begin{table}[htbp]\centering\small
\caption{Snapped 6-31G* for nitrogen (h-BN), $\beta_0=0.0442649864$\,bohr$^{-2}$.}\label{tab:basN}
\begin{tabular}{@{}llrrrrr@{}}\toprule
shell & $\beta$ (bohr$^{-2}$) & $c_s$ & $c_p$ & $n$ & $\beta_{\rm 6\text{-}31G^*}$ & shift (\%)\\\midrule
S (6) & 4173.511 & 0.0018348 &  &  &  & \\
 & 627.4579 & 0.013995 &  &  &  & \\
 & 142.9021 & 0.068587 &  &  &  & \\
 & 40.23433 & 0.232241 &  &  &  & \\
 & 12.82021 & 0.46907 &  &  &  & \\
 & 4.390437 & 0.360455 &  &  &  & \\
SP (3) & 11.626358 & $-$0.114961 & 0.06758 &  &  & \\
 & 2.7886941432 & $-$0.169118 & 0.323907 & 63 & 2.71628 & $+$2.67\\
 & 0.7967697552 & 1.145852 & 0.740895 & 18 & 0.772218 & $+$3.18\\
SP (1) & 0.221324932 & 1 & 1 & 5 & 0.2120313 & $+$4.38\\
D (1) & 0.7967697552 & 1 &  & 18 & 0.8 & $-$0.40\\
\bottomrule\end{tabular}
\end{table}

\begin{table}[htbp]\centering\small
\caption{Hartree--Fock total energies ($E_h$ per cell) at the densities used in Fig.~1. BandITS: closed-shell SCF on the
$\Gamma$-centred mesh shown, Madelung treatment of the exchange divergence, integral threshold $10^{-8}$, convergence $10^{-7}\,E_h$
(energy) and $10^{-5}$ (largest element of the orthogonalised commutator). PySCF: KRHF, \texttt{exxdiv='ewald'}, Gaussian density
fitting (GDF) with def2-universal-jkfit, the same basis and geometry. $\Delta$ = BandITS $-$ PySCF GDF. For $c=30$\,\AA, GDF with an even-tempered auxiliary basis gives $-79.2299236005$ ($\Delta=+12.7$) and mixed density fitting
(MDF) $-79.2299317531$ ($\Delta=+20.9$); the 31\,$\mu E_h$ spread of the PySCF fitting schemes sets the precision of the comparison.}\label{tab:scf}
\begin{tabular}{@{}llrrr@{}}\toprule
system & mesh & BandITS & PySCF GDF & $\Delta$ ($\mu E_h$)\\\midrule
h-BN, $c=10$\,\AA & $2\times2\times1$ & $-79.2437089728$ & $-79.2437125398$ & $+3.6$\\
h-BN, $c=30$\,\AA & $2\times2\times1$ & $-79.2299108616$ & $-79.2299008863$ & $-10.0$\\
diamond & $2\times2\times2$ & $-75.6878675489$ & $-75.6878703273$ & $+2.8$\\
\bottomrule\end{tabular}
\end{table}